\documentclass[a4paper,11pt]{article}
\pdfoutput=1 

\usepackage{jcappub} 
\usepackage[T1]{fontenc} 
\usepackage{orcidlink}
\usepackage{lineno}
\usepackage{xcolor}

\usepackage{multirow}
\usepackage[normalem]{ulem}

\title{\boldmath Atmospheric neutrino constraints on scalar nonstandard interactions from eight years of IceCube DeepCore data}

\author[a,b]{Anuj Kumar Upadhyay\,\orcidlink{0000-0003-1957-2626}}
\author[a,b]{J Krishnamoorthi\,\orcidlink{0009-0006-1352-2248}}
\author[a,1]{Anil Kumar\,\orcidlink{0000-0002-8367-8401}}
\author[a,c]{Sanjib Kumar Agarwalla\,\orcidlink{0000-0002-9714-8866}%
\note{Corresponding author --- Anil Kumar (\href{mailto:anil.k@iopb.res.in}{\texttt{anil.k@iopb.res.in}}).}}

\affiliation[a]{Institute of Physics, Sachivalaya Marg, Sainik School Post, Bhubaneswar 751005, India}
\affiliation[b]{Department of Physics, Aligarh Muslim University, Aligarh 202002, India}
\affiliation[c]{Homi Bhabha National Institute, Training School Complex, Anushakti Nagar, Mumbai 400094, India}

\emailAdd{anuju@iopb.res.in}
\emailAdd{krishnamoorthi.j@iopb.res.in}
\emailAdd{anil.k@iopb.res.in}
\emailAdd{sanjib@iopb.res.in}

\abstract{Atmospheric neutrinos traversing Earth's varying matter density offer a distinctive opportunity to probe environment-dependent neutrino masses arising from scalar nonstandard interactions (SNSI).
We present the first constraints on SNSI from IceCube DeepCore using eight years of publicly available atmospheric neutrino data.
We search for SNSI-induced distortions in the energy and zenith angle distributions of 21,914 events, predominantly from muon neutrino charged-current interactions.
We find no significant evidence for SNSI. Assuming normal mass ordering, a negligible lightest neutrino mass, and a scalar-induced mass correction proportional to the local electron number density, we obtain the individual constraints $-\,0.081\leq\eta_{\mu\tau}\leq0.008$, $-\,0.181\leq\eta_{\mu\mu}\leq0.023$, and $-\,0.181\leq\eta_{\tau\tau}\leq0.023$ at the 90\% confidence level, varying one real SNSI parameter at a time with all others fixed to zero. These constraints are quoted at the reference Earth electron number density.}

\begin{document}
\hfill\texttt{IOP/BBSR/2026-16}
\maketitle
\flushbottom

\section{Introduction} 

Observations of neutrino oscillations~\cite{Super-Kamiokande:1998kpq,SNO:2002tuh} show that at least two neutrinos have nonzero masses, providing clear evidence for physics beyond the Standard Model (SM) of particle physics. Within the SM, neutrinos interact with matter through the weak interaction, mediated by the $W^\pm$ and $Z$ bosons, giving rise to charged-current (CC) and neutral-current (NC) interactions, respectively~\cite{Wolfenstein:1977ue}. These standard interactions (SI) modify neutrino propagation in matter through an additional term in the neutrino Hamiltonian. In particular, the matter potential arising from coherent forward scattering of neutrinos on ambient electrons can resonantly enhance the effective mixing angle for certain combinations of matter density and neutrino energy. This phenomenon, known as the Mikheyev-Smirnov-Wolfenstein (MSW) effect~\cite{Wolfenstein:1977ue,Mikheev:1986gs,Mikheev:1986wj}, plays an important role in our understanding of neutrino oscillations in matter.

Extensions of the SM motivated by neutrino masses and mixing can introduce additional interactions between neutrinos and matter, generally referred to as nonstandard neutrino interactions (NSI). The possibility of such interactions was first discussed in Ref.~\cite{Wolfenstein:1977ue}. In addition to the standard weak interactions, neutrinos can also couple to matter fermions through vector or scalar mediators, giving rise to vector nonstandard neutrino interactions (VNSI) and scalar nonstandard neutrino interactions (SNSI), respectively. VNSI modify neutrino propagation by introducing an additional effective matter potential ($V_{\rm VNSI}$) in the neutrino Hamiltonian,
\begin{equation}
	H_{\rm VNSI}
	=
	\frac{1}{2E_\nu}U\mathrm{diag}(m_1^2,m_2^2,m_3^2)U^\dagger
	+
	V_{\rm SI}+V_{\rm VNSI},
\end{equation}
where $E_\nu$ is the neutrino energy, $U$ is the Pontecorvo-Maki-Nakagawa-Sakata (PMNS) matrix~\cite{Pontecorvo:1957cp,Maki:1962mu,Pontecorvo:1967fh}, and $V_{\rm SI}$ and $V_{\rm VNSI}$ denote the standard and nonstandard matter potentials, respectively. Their effects on three-flavor neutrino oscillations have been extensively investigated in a wide range of neutrino experiments~\cite{VALLE:1987,GUZZO:1991,HUBER:2001,Fornengo:2001,Guzzo:2002,Gonzalez-Garcia:2004,Kopp:2008,Kopp:2010,Mitsuka:2011,Gonzalez-Garcia:2011,Ohlsson:2013,Gonzalez-Garcia:2013,Esmaili:2013,Choubey:2015,Miranda:2015,Mocioiu:2015,Salvado:2016,Farzan:2018,IceCube:2018,Esteban:2018,Proceedings:2019,Khatun:2020,Kumar:2021,HernandezRey:2021,Agarwalla:2021,IceCube:2021,IceCube:2022ubv,ANTARES:2022,Coloma:2023ixt,NOvA:2024lti,KM3NeT:2024pte,Krishnamoorthi:2025wie,Krishnamoorthi:2025efw,Krishnamoorthi:2026zve}.

Scalar NSI induce a correction ($\delta M$) to the neutrino mass matrix. The neutrino propagation Hamiltonian in the presence of scalar NSI is
\begin{equation}
	H_{\rm SNSI}
	=
	\frac{1}{2E_\nu}
	\left(M_0+\delta M\right)
	\left(M_0+\delta M\right)^\dagger
	+
	V_{\rm SI},
	\label{eq:snsi-ham}
\end{equation}
where $M_0$ is the standard neutrino mass matrix in the flavor basis and $\delta M$ is the medium-dependent scalar correction. Thus, SNSI modify the effective mass-squared matrix governing neutrino propagation, leading to phenomenological effects distinct from those of VNSI. SNSI have been studied in the context of reactor, solar, supernova, and long-baseline accelerator neutrino experiments~\cite{Ge:2018uhz,Babu:2019iml,Medhi:2021wxj,Medhi:2022qmu,Denton:2022pxt,Gupta:2023wct,Medhi:2024rsi,Singha:2023set,Sarker:2023qzp,ESSnuSB:2023lbg,Dutta:2024hqq,Sarker:2024ytu,Denton:2024upc,Bezboruah:2024yhk,Pusty:2024hcn,Dutta:2025rxh,Das:2025zts,Flores:2026vbx,Choubey:2026jiq}. The doctoral thesis of Z.~Hu~\cite{Hu:2025SKSNSI} reports a search for SNSI using fully contained atmospheric neutrino events recorded over 1,489 days during the first phase of Super-Kamiokande (SK-I).
The analysis tested diagonal and off-diagonal SNSI parameters one at a time for both neutrino mass orderings, assuming a vanishing lightest neutrino mass, and found no significant evidence for SNSI.

In this work, we perform an independent analysis using eight years of publicly available atmospheric neutrino data from IceCube DeepCore~\cite{DVN/B4RITM_2025}.
Atmospheric neutrinos span a wide range of baselines and traverse different layers of Earth, allowing us to probe a scalar-induced correction to the neutrino mass matrix that scales linearly with the local electron number density.
The golden event sample is dominated by $\nu_\mu$ charged-current interactions and is particularly sensitive to $\nu_\mu$ disappearance.
We therefore constrain the SNSI parameters $\eta_{\mu\mu}$, $\eta_{\tau\tau}$, and $\eta_{\mu\tau}$ in the $2$--$3$ block of the mass matrix, varying one parameter at a time.
Previous studies have used this sample to test several scenarios beyond the Standard Model, including VNSI~\cite{Krishnamoorthi:2025efw,Krishnamoorthi:2026zve}, nonunitary neutrino mixing~\cite{Chattopadhyay:2026cbo}, and long-range neutrino interactions~\cite{Garg:2026rmy,Garg:2026gwx}.

\section{Formalism of Scalar NSI} 
\label{sec:formalism}

In the local-density approximation, the effective Lagrangian describing scalar nonstandard neutrino interactions can be written as~\cite{Ge:2018uhz,Babu:2019iml}
\begin{equation}
 \mathcal{L}^{\rm eff}_{\rm SNSI} = -\sum_{f}\sum_{\alpha,\beta}
 \frac{y_f y_{\alpha\beta}}{m^2_\phi}
 \left(\bar{\nu}_\alpha \nu_\beta\right)\left(\bar{f}f\right) \,,
    \label{eq:snsi_lagragian}
\end{equation}
where $m_\phi$ denotes the mass of the scalar mediator $\phi$, while $y_f$ and $y_{\alpha\beta}$ are its Yukawa couplings to matter fermions $f\in\{e,u,d\}$ and neutrinos of flavors $\alpha,\beta\in\{e,\mu,\tau\}$, respectively.
With the vacuum mass term $-\bar{\nu}M_0\nu$, the sign convention in Eq.~\eqref{eq:snsi_lagragian} implies that a positive real product $y_f y_{\alpha\beta}$ contributes positively to $\delta M_{\alpha\beta}$.
The scalar interaction induces a medium-dependent correction to the neutrino mass matrix. For clarity, we omit the standard weak matter potential and write the Dirac equation as~\cite{Ge:2018uhz}
\begin{equation}
 i\gamma^\mu\partial_\mu\nu_\alpha
 -\sum_{\beta}\left[(M_0)_{\alpha\beta}
 +\frac{y_{\alpha\beta}}{m^2_\phi}\sum_f N_f y_f\right]\nu_\beta = 0 \,,
    \label{eq:dirac_eq_snsi}
\end{equation}
where $N_f$ denotes the medium contribution to the scalar density $\langle\bar{f}f\rangle$. For nonrelativistic electrons, $N_e$ is approximately the electron number density.
The correction to the neutrino mass matrix is thus $\delta M_{\alpha\beta} = (y_{\alpha\beta}/m^2_\phi)\sum_f N_f y_f$.
In the flavor basis, we parametrize $\delta M$ as~\cite{Ge:2018uhz}
\begin{equation}
 \delta M = \sqrt{|\Delta m^2_{31}|}
 \begin{pmatrix}
 \eta_{ee} & \eta_{e\mu} & \eta_{e\tau} \\
 \eta^\ast_{e\mu} & \eta_{\mu\mu} & \eta_{\mu\tau} \\
 \eta^\ast_{e\tau} & \eta^\ast_{\mu\tau} & \eta_{\tau\tau}
 \end{pmatrix} \,,
    \label{eq:dm_snsi_matrix}
\end{equation}
where the factor $\sqrt{|\Delta m^2_{31}|}$ makes the scalar NSI parameters $\eta_{\alpha\beta}$ dimensionless.
We take $\delta M$ to be Hermitian. The diagonal parameters $\eta_{\alpha\alpha}$ are therefore real, while the off-diagonal parameters can be complex, with $\eta_{\alpha\beta} = |\eta_{\alpha\beta}|e^{i\phi_{\alpha\beta}}$.

Comparing Eqs.~\eqref{eq:dirac_eq_snsi} and~\eqref{eq:dm_snsi_matrix}, we obtain
\begin{equation}
\eta_{\alpha\beta} = \frac{y_{\alpha\beta}}{m^2_{\phi}\sqrt{|\Delta m^2_{31}|}} \sum_{f} N_f y_f\,.
\end{equation}
For atmospheric neutrinos traversing Earth, the matter density and composition vary along the neutrino trajectory.
The spatial variation of the scalar-induced mass correction depends on the couplings of the scalar mediator to the different matter fermions and on their respective number densities.
In this analysis, we adopt an effective parametrization in which the total scalar-induced mass correction scales with the local electron number density. This parametrization is motivated by the scenario in which the scalar mediator couples predominantly to electrons, whose number density in the nonrelativistic limit can be approximated by the local electron number density. For general couplings to different matter fermions, this scaling constitutes a benchmark assumption. Accordingly, we parametrize the SNSI strength as
\begin{equation}
 \eta_{\alpha\beta} (r) = \left(\frac{\rho_\text{PREM}(r) \times Y_e (r)}{\rho^\oplus_\text{avg} \times Y^\text{avg}_e}\right) \eta^\oplus_{\alpha\beta} \,, 
 \label{eq:normalized_eta}
\end{equation}
where $\rho_\text{PREM}(r)$ is Earth's matter density at a distance $r$ from its center, as given by the Preliminary Reference Earth Model (PREM)~\cite{Dziewonski:1981xy}, and $Y_e (r)$ is the electron fraction in the different layers of Earth. We take $Y_e = 0.4656$ for the inner and outer cores and $Y_e = 0.4957$ for the mantle, following Ref.~\cite{Rott:2015kwa}. In Eq.~\eqref{eq:normalized_eta}, we normalize the SNSI parameters with respect to the average Earth density $\rho^\oplus_\text{avg}=5.53$ g/cm$^3$ and the mass-weighted average electron fraction $Y^\text{avg}_e = 0.482$. Throughout this analysis, we constrain $\eta^\oplus_{\alpha\beta}$ at these reference values. The density-dependent parametrization adopted in Eq.~\eqref{eq:normalized_eta} is valid within the local-density approximation, which requires the interaction range of the scalar mediator to be much shorter than the length scales over which Earth's matter density varies. For ultralight scalar mediators, the scalar-induced correction to the neutrino mass matrix is generally nonlocal and depends on the spatial distribution of matter through the corresponding Yukawa Green's function~\cite{Babu:2019iml}. In this regime, the scalar field need not follow the local electron number density and can remain nonzero outside Earth. In the present work, we restrict our analysis to the local-density regime and leave a dedicated investigation of long-range scalar-mediated neutrino interactions for future work.

Assuming the same scaling with electron number density, we relate the atmospheric SNSI parameters to those used in long-baseline (LBL) and solar neutrino analyses through
\begin{equation}
 \eta^\oplus_\text{LBL, Sol} = \frac{\rho^{\oplus,\odot}_{\rm ref} Y_e^{\rm ref}}{\rho^{\oplus}_{\rm avg}Y_e^{\rm avg}}
 \sqrt{\frac{|\Delta m_{31}^{2}|}{|\Delta m_{\rm ref}^{2}|}}
 \;\eta^{\oplus}_{\rm Atm} \,,
    \label{eq:atm_conversion_1}
\end{equation}
\begin{equation}
	\eta^\oplus_\text{LBL} = 0.56 \, \eta^\oplus_{\rm Atm} \,, \quad \eta^\odot_\text{Solar} = 1.08\times 10^2 \, \eta^\oplus_{\rm Atm} \,,
	\label{eq:atm_conversion}
\end{equation}
where $\eta^\oplus_\text{LBL}$ and $\eta^\odot_\text{Solar}$ denote the SNSI parameters at the long-baseline and solar reference densities, respectively. We take $\rho^\oplus_\text{ref} = 3$~g/cm$^3$ for long-baseline experiments and $\rho^\odot_\text{ref} = 100$~g/cm$^3$ for solar neutrinos, with $Y^\text{ref}_e = 0.5$ in both cases. The reference mass-squared difference $\Delta m^2_{\rm ref}$ used to normalize $\delta M$ is $\Delta m^2_{31}$ for long-baseline experiments and $\Delta m^2_{21}$ for solar neutrinos.

Finally, expanding Eq.~\eqref{eq:snsi-ham}, we obtain the neutrino propagation Hamiltonian in the presence of SNSI,
\begin{equation}
		H_{\mathrm{SNSI}}
		=
		\frac{M_0 M_0^\dagger}{2E_\nu}
		+\frac{M_0\delta M^\dagger+\delta M M_0^\dagger}{2E_\nu}\\
		+\frac{\delta M\delta M^\dagger}{2E_\nu}
		+V_{\mathrm{SI}},
	\label{eq:hamiltonian}
\end{equation}
where $M_0$ is the standard neutrino mass matrix in the flavor basis and $\delta M$ is the medium-dependent correction induced by scalar NSI. The standard mass matrix is given by
\begin{equation}
	M_0 =
	U\,\mathrm{diag}\left(
	m_1,\,
	\sqrt{m_1^2+\Delta m_{21}^2},\,
	\sqrt{m_1^2+\Delta m_{31}^2}
	\right)U^\dagger,
	\label{eq:mass_matrix}
\end{equation}
assuming normal mass ordering (NO). Here, $m_1$ is the lightest neutrino mass, and $\Delta m_{21}^2$ and $\Delta m_{31}^2$ are the solar and atmospheric mass-squared differences, respectively. The standard matter potential is $V_{\mathrm{SI}}=\mathrm{diag}(\sqrt{2}G_F N_e,0,0)$, where $G_F$ is the Fermi constant and $N_e$ is the electron number density in matter. In the presence of SNSI, the oscillation probabilities depend on the absolute neutrino mass scale. We fix $m_1=10^{-5}$~eV in our main analysis. For NO, the combined analysis of cosmological and terrestrial data in Ref.~\cite{GAMBITCosmologyWorkgroup:2020rmf} gives a 95\% upper bound of $0.037$~eV on $m_1$. As discussed in Section~\ref{sec:snsiresults}, allowing $m_1$ to vary between $0$ and $0.04$~eV in the fit has little effect on the best-fit SNSI parameters.

We assume NO throughout the main analysis. The global fits in Refs.~\cite{Capozzi:2026uaf,Esteban:2026few,Beccaria:2026uzw} favor NO over inverted mass ordering (IO) at a nominal significance of $3.8$--$3.9\sigma$. We also examine the impact of IO on the expected SNSI sensitivities in Appendix~\ref{app:MO_impact}. Equation~\eqref{eq:dm_snsi_matrix} contains six independent entries, $\eta_{ee}$, $\eta_{e\mu}$, $\eta_{e\tau}$, $\eta_{\mu\tau}$, $\eta_{\mu\mu}$, and $\eta_{\tau\tau}$. We have checked that the sample, which is dominated by $\nu_\mu$ CC events, has no appreciable sensitivity to $\eta_{ee}$, $\eta_{e\mu}$, or $\eta_{e\tau}$. Therefore, we restrict our analysis to the three SNSI parameters $\eta_{\mu\tau}$, $\eta_{\mu\mu}$, and $\eta_{\tau\tau}$, varying each parameter individually while keeping the others fixed at zero.

\begin{figure}[htp!]
	\centering
	\includegraphics[width=0.9\linewidth]{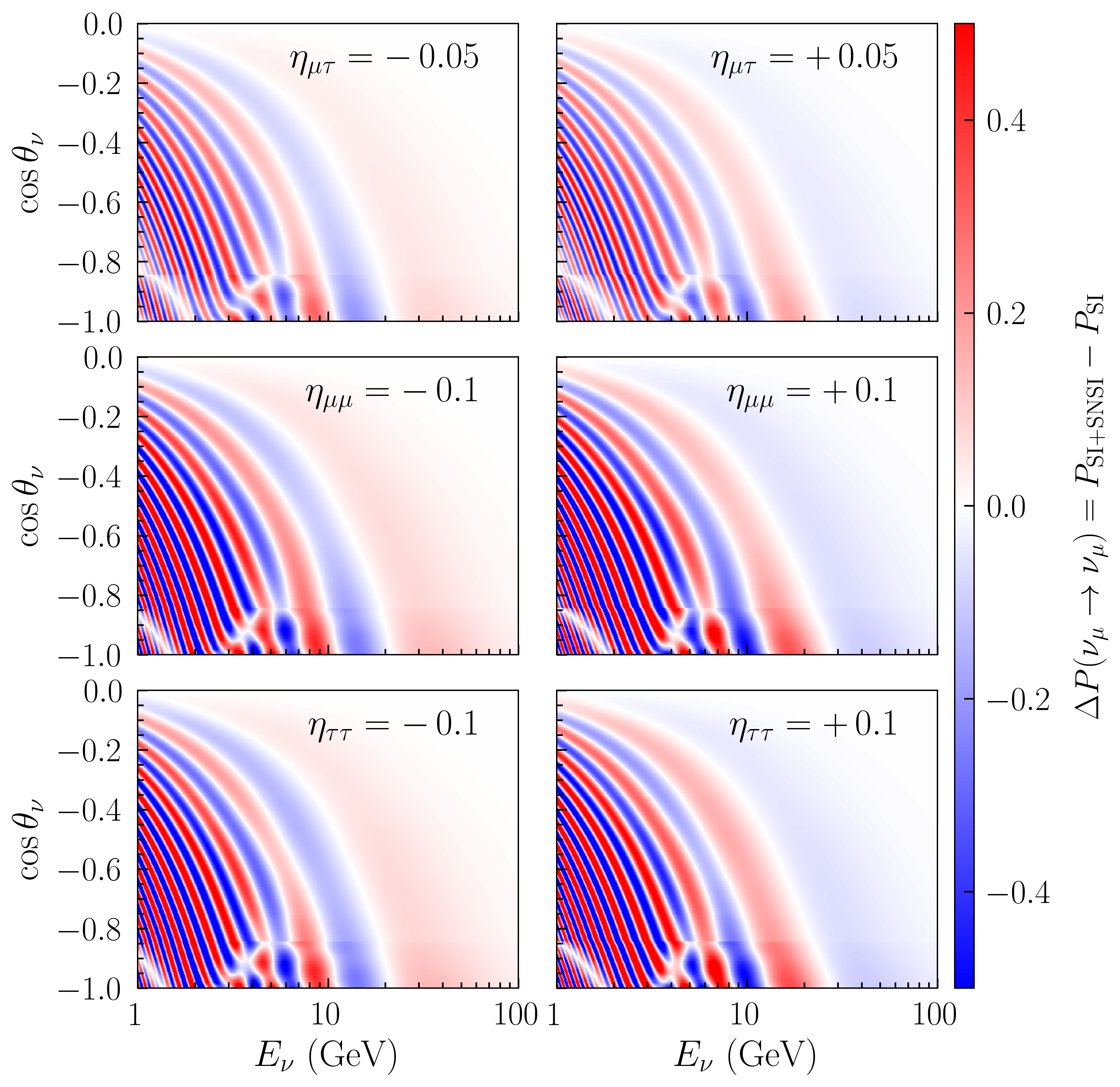}
	\caption{Three-flavor $P(\nu_\mu \rightarrow \nu_\mu)$ survival probability differences between the SI$+$SNSI and SI scenarios in the ($E_\nu$, $\cos\theta_\nu$) plane. The top, middle, and bottom panels correspond to $\eta_{\mu\tau}=\pm\,0.05$, $\eta_{\mu\mu}=\pm\,0.1$, and $\eta_{\tau\tau}=\pm0.1$, respectively, with only one SNSI parameter nonzero at a time.}
	\label{fig:prob_dif_mumu_mutau}
\end{figure}

\section{Effects of SNSI on neutrino oscillations}

Figure~\ref{fig:prob_dif_mumu_mutau} shows the effect of SNSI on the $\nu_\mu$ survival probability, $P(\nu_\mu\rightarrow\nu_\mu)$, expressed as the difference between the SI$+$SNSI and SI scenarios in the ($E_\nu$, $\cos\theta_\nu$) plane. The figure considers representative values of $\eta_{\mu\tau}=\pm \,0.05$, $\eta_{\mu\mu}=\pm\,0.1$, and $\eta_{\tau\tau}=\pm\,0.1$, with only one SNSI parameter nonzero at a time. For positive (negative) values of either $\eta_{\mu\mu}$ or $\eta_{\tau\tau}$, the oscillation pattern is shifted toward higher (lower) energies relative to the SI case across all zenith angles. This behavior can be understood in terms of the modifications to the effective oscillation parameters induced by SNSI, as discussed in detail in Ref.~\cite{Choubey:2026ihy}. Consequently, either diagonal parameter can produce a nonzero probability difference over a broad region of the ($E_\nu$, $\cos\theta_\nu$) plane. A similar energy shift of the oscillation pattern is observed for $\eta_{\mu\tau}$. These distributions identify the regions of true neutrino energy and zenith angle in which the survival probability is most sensitive to SNSI.


\section{Neutrino events at IceCube DeepCore} 
\label{sec:events}

The IceCube Neutrino Observatory~\cite{IceCube:2016zyt} is a one-cubic-kilometer neutrino detector located at the geographic South Pole. It consists of 5160 Digital Optical Modules (DOMs)~\cite{Abbasi_2010} deployed on 86 vertical strings at depths of 1450~m to 2450~m in the Antarctic ice. Each DOM contains a downward-facing 10-inch photomultiplier tube (PMT)~\cite{Abbasi_2010}, which records the Cherenkov photons produced by relativistic charged leptons and hadrons generated during neutrino interactions with the ice. IceCube DeepCore, the densely instrumented central subarray of IceCube~\cite{IceCube:2011ucd}, comprises eight additional strings surrounded by seven standard IceCube strings. The eight DeepCore strings are equipped with DOMs with higher quantum efficiency, and both the horizontal separation between adjacent strings and the vertical separation between consecutive DOMs are smaller than in the rest of the array. This denser instrumentation enables DeepCore to detect atmospheric neutrinos with energies in the multi-GeV range, making it suitable for probing physics with atmospheric neutrino oscillations~\cite{IceCube:2014flw,IceCube:2017lak,IceCube:2018,IceCube:2019dqi,IceCube:2020phf,IceCube:2020tka,IceCube:2021,IceCubeCollaboration:2023wtb,IceCubeCollaboration:2024ssx,IceCubeCollaboration:2024nle,IceCube:2024pky,IceCube:2024dlz,IceCube:2025kve,Chattopadhyay:2025ulr}.

The signals from the PMTs contain information about the incoming neutrino energy and direction, as well as the event topology, which can be used for particle identification (PID). $\nu_\mu$ CC interactions typically produce track-like signatures, whereas $\nu_e$ CC, $\nu_\tau$ CC, and NC interactions of all flavors generally produce cascade-like signatures. A small fraction of $\nu_\tau$ CC interactions can also produce track-like signatures through the decay $\tau\rightarrow \mu\nu_\tau\bar{\nu}_\mu$. The sample includes both neutrino and antineutrino interactions, which IceCube cannot distinguish on an event-by-event basis. In the present analysis, we use the publicly available atmospheric neutrino event sample collected by IceCube DeepCore in 2011--2019, corresponding to approximately eight years of livetime. The sample spans reconstructed neutrino energies from $6.3$ to $158.5$~GeV and reconstructed zenith angles satisfying $\cos\theta_\text{reco}\in[-1,0.1]$. This high-purity sample of 21,914 events, dominated by $\nu_\mu$ CC interactions, is known as the \textit{golden event sample}~\cite{DVN/B4RITM_2025,IceCubeCollaboration:2023wtb}. The event selection excludes DOM hits from photons that have undergone significant scattering in the ice. Details of the data acquisition, detector calibration, event selection, filtering, simulation, and reconstruction of the data and corresponding Monte Carlo (MC) samples are provided in Ref.~\cite{IceCubeCollaboration:2023wtb}.

We bin the events in reconstructed neutrino energy ($E_\text{reco}$), the cosine of the reconstructed zenith angle ($\cos\theta_\text{reco}$), and the PID score. The PID score represents the probability that an event is consistent with a $\nu_\mu$ CC interaction. The reconstructed energy is divided into 10 logarithmically spaced bins over the range $6.3$ to $158.5$~GeV. We merge the two highest-energy bins to have sufficient statistics. The observable $\cos\theta_\text{reco}$ is divided into 10 linearly spaced bins over the range $[-\,1, \, 0.1]$. The PID variable is divided into two bins, corresponding to track-like events (PID scores of $0.75$--$1.0$) and mixed events (PID scores of $0.55$--$0.75$). Cascade-like events with PID scores below $0.55$ are excluded by the IceCube Collaboration to maintain a high-purity $\nu_\mu$ CC event sample. To perform the analysis, we reweight each MC event according to the atmospheric neutrino flux, neutrino interaction cross section, neutrino oscillation probability, and detector response using the open-source PISA framework~\cite{IceCube:2018ikn} provided by the IceCube Collaboration. For the present analysis, we modify the oscillation probability calculations in PISA to incorporate SNSI.

\begin{figure}[htp!]
	\centering
	\includegraphics[width=0.9\linewidth]{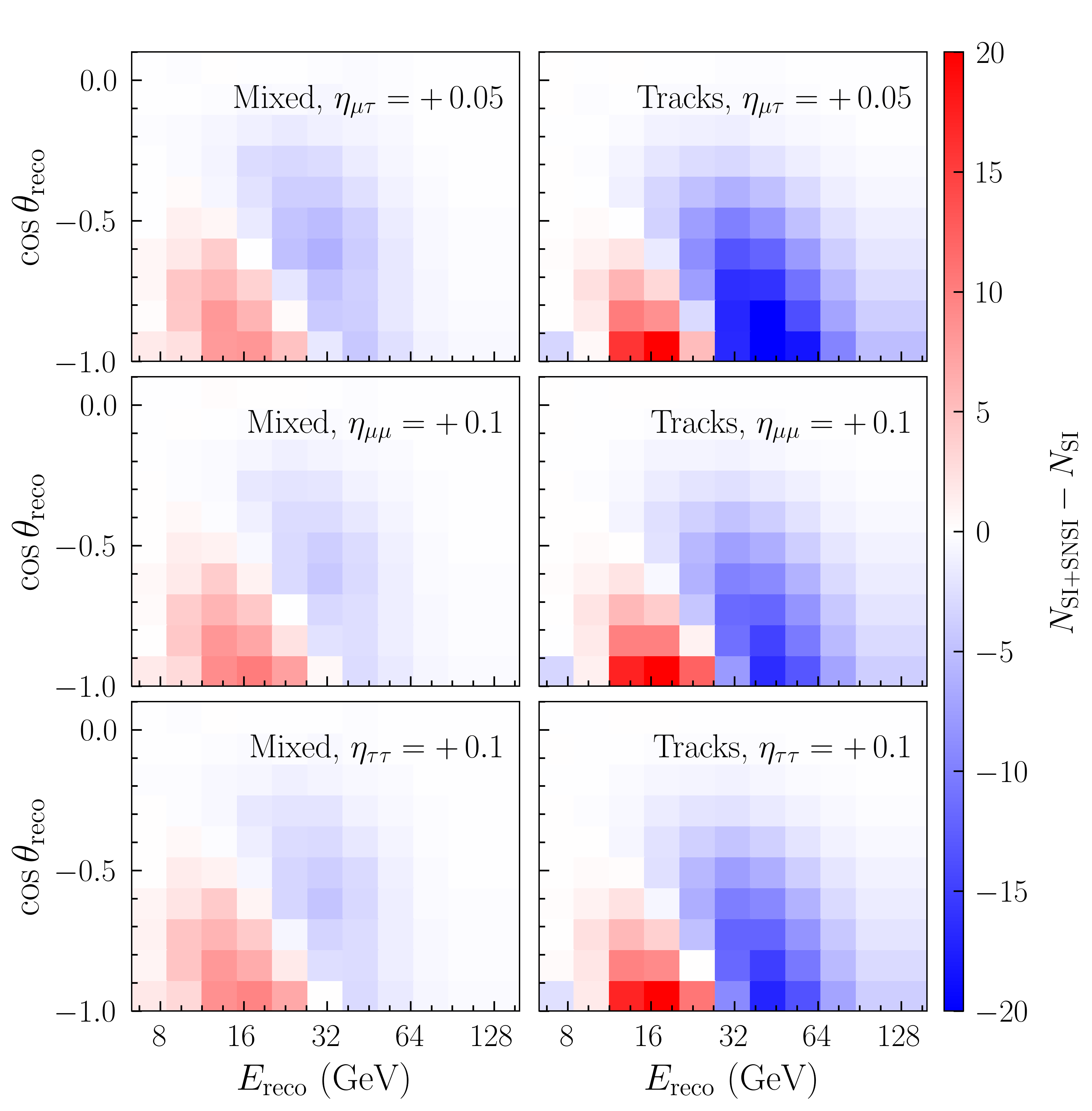}
	\caption{Differences in the expected event counts between the SI$+$SNSI and SI scenarios in the reconstructed ($E_\text{reco}$, $\cos\theta_\text{reco}$) plane. The top, middle, and bottom panels correspond to $\eta_{\mu\tau}=+\,0.05$, $\eta_{\mu\mu}=+\,0.1$, and $\eta_{\tau\tau}=+\,0.1$, respectively, with one SNSI parameter considered at a time and all other SNSI parameters set to zero. The left and right panels show the distributions for the mixed and track-like event samples, respectively. We use the nominal values of the nuisance parameters listed in Table~\ref{tab:systematic_params}.}
	\label{fig:event_dif_pos}
\end{figure} 

Figure~\ref{fig:event_dif_pos} shows the differences in expected event counts between the SI$+$SNSI and SI scenarios as functions of the reconstructed neutrino energy ($E_\text{reco}$) and the cosine of the reconstructed zenith angle ($\cos\theta_\text{reco}$). These distributions identify the bins most sensitive to SNSI. The left (right) panels correspond to the mixed (track-like) PID bin. The top, middle, and bottom panels show the event differences for the SNSI parameters $\eta_{\mu\tau} = +\,0.05$, $\eta_{\mu\mu} = +\,0.1$, and $\eta_{\tau\tau}=+\,0.1$, respectively. Only one SNSI parameter is nonzero at a time. For all three parameters, the patterns in the event counts reflect the features of the probability differences in Fig.~\ref{fig:prob_dif_mumu_mutau}. This demonstrates that the characteristic effects of SNSI on neutrino oscillations are retained at the reconstructed event level, even after accounting for contributions from all neutrino flavors, neutrino interaction kinematics, and the detector response. Appendix~\ref{app:neg_event_diff} shows the corresponding distributions for negative values of the SNSI parameters.


\section{Numerical analysis} 

In this analysis, we constrain the SNSI parameters $\eta_{\mu\mu}$, $\eta_{\tau\tau}$, and $\eta_{\mu\tau}$ one at a time, while keeping all other SNSI parameters at zero. We compare the observed and expected event counts in a frequentist analysis using the modified binned $\chi^2$ statistic~\cite{IceCubeCollaboration:2023wtb}
\begin{equation}
 \chi^2_{\rm mod} = \sum_{i \in {\rm bins}} \frac{(N_i^{\rm exp} - N_i^{\rm obs})^2}{N_i^{\rm exp} + (\sigma_i^{\rm sim})^2} + \sum_{j \in {\rm syst}} \frac{(s_j - \hat{s}_j)^2}{\sigma^2_{s_j}}\,,
    \label{eq:mod_chi2}
\end{equation}
where $N_i^{\rm obs}$ and $N_i^{\rm exp}$ denote the observed and expected event counts in the $i^{\rm th}$ bin, respectively. The quantity $\sigma_i^{\rm sim}$ represents the statistical uncertainty due to the finite size of the MC sample. The second term sums the Gaussian pull penalties over the nuisance parameters with priors. For the $j^{\rm th}$ such parameter, $s_j$ is its value in the fit, $\hat{s}_j$ is its nominal value, and $\sigma_{s_j}$ is its corresponding $1\sigma$ prior uncertainty.

\begin{table}[htbp]
	\centering
	\small
	\setlength{\tabcolsep}{4pt}
	\renewcommand{\arraystretch}{1.15}
	
	\resizebox{\textwidth}{!}{%
		\begin{tabular}{lcccccc}
			\hline
			\hline
			\textbf{Parameter}
			& \textbf{Best-fit} ($\eta_{\mu\tau}$)
			& \textbf{Best-fit} ($\eta_{\mu\mu}$)
			& \textbf{Best-fit} ($\eta_{\tau\tau}$)
			& \textbf{Nominal value}
			& \textbf{Prior ($1\sigma$)}
			& \textbf{Range} \\
			\hline
			
			\multicolumn{7}{l}{\textbf{Detector:}} \\
			DOM efficiency
			& 1.0585 & 1.0597 & 1.0594 & 1.0
			& $\pm\,0.1$ & [0.8, 1.2] \\
			
			Ice absorption
			& 0.968 & 0.968 & 0.968 & 1.0
			& Unconstrained & [0.9, 1.1] \\
			
			Ice scattering
			& 0.989 & 0.989 & 0.989 & 1.05
			& Unconstrained & [0.95, 1.15] \\
			
			Relative eff. $p_0$
			& $-\,0.286$ & $-\,0.283$ & $-\,0.287$ & 0.10
			& Unconstrained & [$-\,2.0$, 1.0] \\
			
			Relative eff. $p_1$
			& $-\,0.041$ & $-\,0.042$ & $-\,0.042$ & $-\,0.05$
			& Unconstrained & [$-\,0.2$, 0.2] \\
			
			\hline
			\multicolumn{7}{l}{\textbf{Atmospheric neutrino flux:}} \\
			
			$\Delta \gamma_{\nu}$
			& 0.061 & 0.062 & 0.062 & 0.0
			& $\pm\,0.1$ & [$-\,0.5$, 0.5] \\
			
			$\Delta \pi^+ \text{ yields [A-F]}$
			& 0.046 & 0.047 & 0.046 & 0.0
			& $\pm\,0.3$ & [$-\,1.5$, 1.5] \\
			
			$\Delta \pi^+ \text{ yields G}$
			& $-\,0.05$ & $-\,0.05$ & $-\,0.05$ & 0.0
			& $\pm\,0.3$ & [$-\,1.5$, 1.5] \\
			
			$\Delta \pi^+ \text{ yields H}$
			& $-\,0.017$ & $-\,0.016$ & $-\,0.016$ & 0.0
			& $\pm\,0.15$ & [$-\,0.75$, 0.75] \\
			
			$\Delta K^+ \text{ yields W}$
			& 0.079 & 0.078 & 0.079 & 0.0
			& $\pm\,0.4$ & [$-\,2.0$, 2.0] \\
			
			$\Delta K^+ \text{ yields Y}$
			& 0.104 & 0.102 & 0.103 & 0.0
			& $\pm\,0.3$ & [$-\,1.5$, 1.5] \\
			
			$\Delta K^- \text{ yields K}$
			& $-\,0.0094$ & $-\,0.0097$ & $-\,0.0092$ & 0.0
			& $\pm\,0.4$ & [$-\,2.0$, 2.0] \\
			
			\hline
			\multicolumn{7}{l}{\textbf{Neutrino interaction cross section:}} \\
			
			$M_A^{\text{CCQE}}$ (in $\sigma$)
			& 0.051 & 0.054 & 0.050 & 0.0
			& $\pm\,1.0$ & [$-\,2.0$, 2.0] \\
			
			$M_A^{\text{CCRES}}$ (in $\sigma$)
			& 0.613 & 0.610 & 0.605 & 0.0
			& $\pm\,1.0$ & [$-\,2.0$, 2.0] \\
			
			DIS CSMS
			& 0.047 & 0.049 & 0.047 & 0.0
			& $\pm\,1.0$ & [$-\,3.0$, 3.0] \\
			
			$\sigma_{\rm NC}/\sigma_{\rm CC}$
			& 1.122 & 1.119 & 1.120 & 1.0
			& $\pm\,0.2$ & [0.5, 1.5] \\
			
			\hline
			\multicolumn{7}{l}{\textbf{Normalization:}} \\
			
			$A_{\text{eff}}$ scale
			& 0.834 & 0.832 & 0.832 & 1.0
			& Unconstrained & [0.6, 1.4] \\
			
			\hline
			\multicolumn{7}{l}{\textbf{Atmospheric muons:}} \\
			
			Atm. $\mu$ scale
			& 1.314 & 1.313 & 1.323 & 1.0
			& Unconstrained & [0.7, 1.5] \\
			
			\hline
			\multicolumn{7}{l}{\textbf{Oscillations:}} \\
			
			$\theta_{23}$
			& 45.329$^\circ$ & 48.761$^\circ$ & 41.820$^\circ$
			& 45.573$^\circ$ & Unconstrained & [$38^\circ$, $52^\circ$] \\
			
			$\Delta m^2_{31}$
			& 0.002691 eV$^2$ & 0.002682 eV$^2$
			& 0.002679 eV$^2$ & 0.002484 eV$^2$
			& Unconstrained & [0.002, 0.003] eV$^2$ \\
			
			\hline
			\hline
		\end{tabular}%
	}
	
	\caption{Best-fit values of the nuisance parameters in the three separate SNSI fits, together with their nominal values, priors, and allowed ranges.}
	\label{tab:systematic_params}
\end{table}


The systematic uncertainties are incorporated through nuisance parameters that modify the expected event rates by reweighting the MC events. Following the methodology described in Ref.~\cite{IceCubeCollaboration:2023wtb}, we consider 20 nuisance parameters, which are listed in Table~\ref{tab:systematic_params}. These parameters describe uncertainties in the atmospheric neutrino flux, the oscillation parameters $\theta_{23}$ and $\Delta m^2_{31}$, the neutrino interaction cross sections, the detector response, and the overall normalizations of the neutrino and atmospheric muon samples. The detector-related uncertainties include the DOM efficiency, which affects the detection probability of Cherenkov photons, and the absorption and scattering coefficients of the surrounding ice. The relative efficiency parameters, $p_0$ and $p_1$~\cite{IceCube:2023ahv}, account for the effect of refrozen ice in the drill holes on the angular acceptance of the DOMs. We use the atmospheric neutrino flux at the South Pole predicted by the model of Ref.~\cite{Honda:2015fha}. We account for uncertainties in the spectral index through $\Delta\gamma_\nu$ and vary the pion and kaon production yields in different regions of phase space following the prescription of Barr et al.~\cite{Barr:2006it}.

Four parameters describe the neutrino interaction cross-section uncertainties. Two account for uncertainties in the axial masses for quasielastic and resonant interactions. The third interpolates between the GENIE~\cite{GENIE-cross} and CSMS~\cite{Cooper-Sarkar:2011jtt} cross sections for deep inelastic scattering. The fourth is the ratio of the NC to CC cross sections. In minimizing $\chi^2_{\rm mod}$ in Eq.~\eqref{eq:mod_chi2}, we vary the nuisance parameters within the ranges given in Table~\ref{tab:systematic_params} and apply the listed priors.

The remaining neutrino oscillation parameters $\theta_{12}$, $\theta_{13}$, and $\Delta m^2_{21}$ are fixed to their best-fit values from NuFIT~v5.2~\cite{Esteban:2020cvm}. We fix $\delta_\text{CP}=0$, since its impact on atmospheric neutrino oscillations in the energy and baseline range considered here is negligible. We fix the lightest neutrino mass in Eq.~\eqref{eq:mass_matrix} to $m_1=10^{-5}$~eV in the main fit. As a robustness check, we also allow $m_1$ to vary between $0$ and $0.04$~eV, which has small effect on result as discussed in Sec.~\ref{sec:snsiresults}. Appendix~\ref{app:m1_impact} compares the Asimov sensitivities for two assumed values of $m_1$, $10^{-5}$~eV and $0.04$~eV. We assume NO in the main analysis. Appendix~\ref{app:MO_impact} examines the effects of allowing both mass orderings in the fit and of assuming IO as the true ordering.

\section{Results}
\label{sec:snsiresults}

First, we perform fits in which one of the SNSI parameters ($\eta_{\mu\tau}$, $\eta_{\mu\mu}$, and $\eta_{\tau\tau}$) is varied at a time together with all nuisance parameters considered in the analysis. The best-fit values are
\begin{align}
	|\eta_{\mu\tau}| &= 0.035 \,, \quad \phi_{\mu\tau} = 171.9^\circ \,, \\
	\eta_{\mu\mu} &= -\, 0.078 \,, \\
	\eta_{\tau\tau} &= -\, 0.077 \,.
\end{align}
The best-fit values of the nuisance parameters for these fits are listed in Table~\ref{tab:systematic_params}.
The sensitivity to reject the SI scenario is quantified by $\Delta \chi^2_\text{SI-SNSI}$, which is defined as
\begin{equation}
	\Delta \chi^2_\text{SI-SNSI} = \chi^2_\text{SI} - \chi^2_\text{SNSI}
\end{equation}
where $\chi^2_\text{SI}$ is minimized over all nuisance parameters with $\eta_{\alpha\beta}=0$, and $\chi^2_\text{SNSI}$ is minimized over the nuisance parameters and the SNSI parameter under consideration. For the $\eta_{\mu\tau}$ fit, we obtain $\Delta \chi^2_\text{SI-SNSI}=1.86$. Using 500 statistically fluctuated pseudo-experiments, we find a $p$-value of 0.282, corresponding to a significance of approximately $0.58\sigma$ following Ref.~\cite{Cowan:2010js}. For the $\eta_{\mu\mu}$ fit, we obtain $\Delta \chi^2_\text{SI-SNSI}=1.77$ and a $p$-value of 0.20 (approximately $0.84\sigma$). Both results are consistent with the SI hypothesis, as is the result for $\eta_{\tau\tau}$.

The goodness-of-fit (GOF) $p$-value is 0.25 for both the $\eta_{\mu\tau}$ and $\eta_{\mu\mu}$ fits, indicating good agreement between the data and the best-fit MC predictions. Appendix~\ref{app:data_mc} compares the observed and predicted event distributions.

We also examine how allowing the lightest neutrino mass $m_1$ to vary in the fit affects the SNSI constraints. For $\eta_{\mu\mu}$ and $\eta_{\tau\tau}$, the fitted values of $m_1$ are close to zero, while the corresponding best-fit SNSI parameter values and the observed $\Delta\chi^2_\text{SI-SNSI}$ remain essentially unchanged relative to the fit with fixed $m_1$. In the case of $\eta_{\mu\tau}$, the fitted value of $m_1$ approaches the upper end of the scan range, $0.04$~eV. Nevertheless, the best-fit values of $|\eta_{\mu\tau}|$ and $\phi_{\mu\tau}$, as well as the observed $\Delta\chi^2_\text{SI-SNSI}$, remain close to those obtained with $m_1$ fixed. Therefore, we use $m_1=10^{-5}$~eV in the main fit. Appendix~\ref{app:m1_impact} compares the expected sensitivities for $m_1=10^{-5}$~eV and $m_1=0.04$~eV, with $m_1$ fixed in each fit to the value used to generate the corresponding Asimov data set.

To constrain a given SNSI parameter, we use the test statistic
\begin{equation}
	\Delta\chi^2_\text{mod} = \chi^2_\text{mod}~(\eta_{\alpha\beta}~\text{fixed}) - \chi^2_\text{mod}~(\eta_{\alpha\beta}~\text{free}),
\end{equation}
where the two terms are the minima of $\chi^2_\text{mod}$ with $\eta_{\alpha\beta}$ fixed at the test value and free to vary, respectively. We minimize over all nuisance parameters in both fits and evaluate $\Delta\chi^2_\text{mod}$ at each point in the scan over $\eta_{\alpha\beta}$.

\begin{figure}[htp!]
 \centering
 \includegraphics[width=0.49\linewidth]{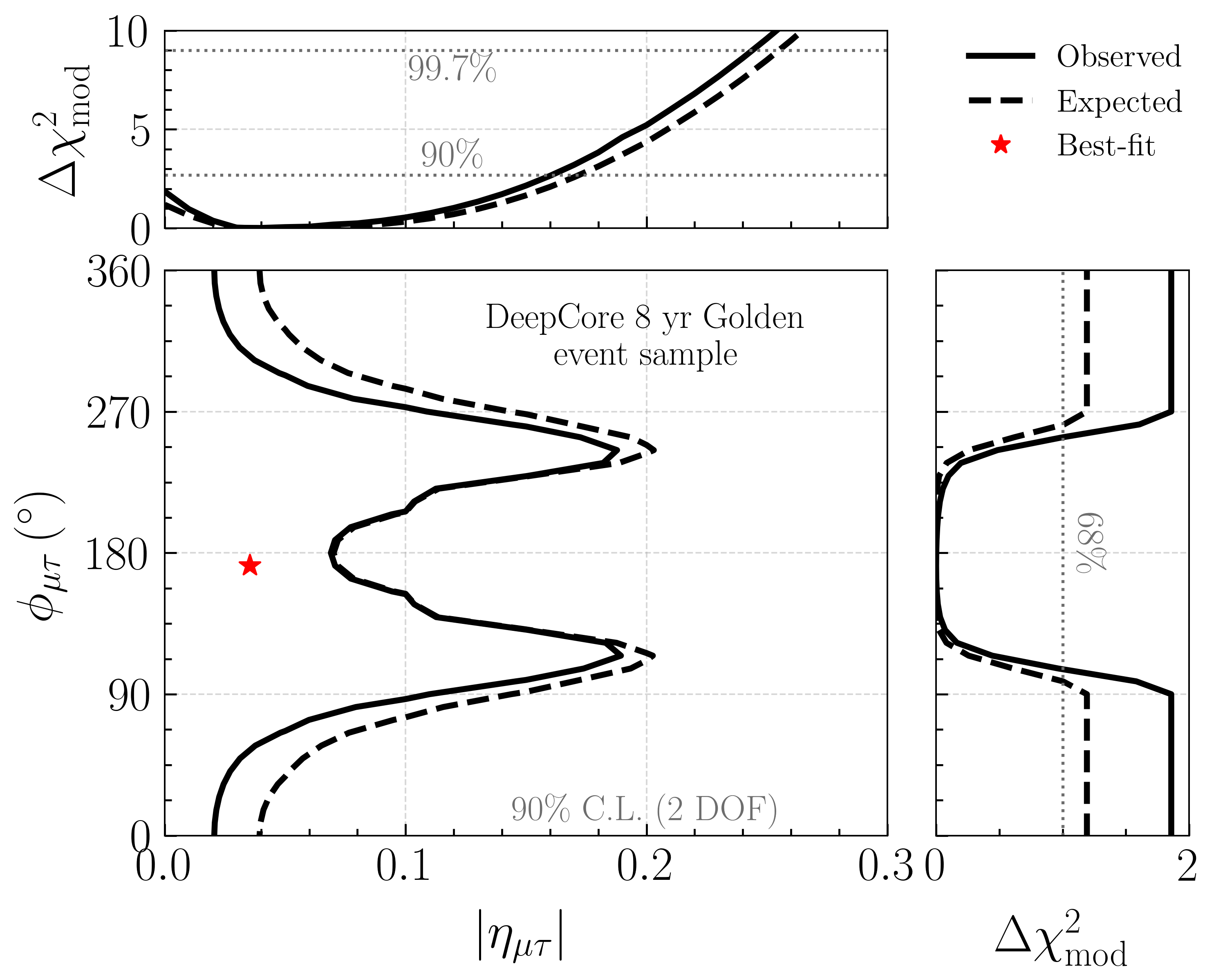}
 \includegraphics[width=0.49\linewidth]{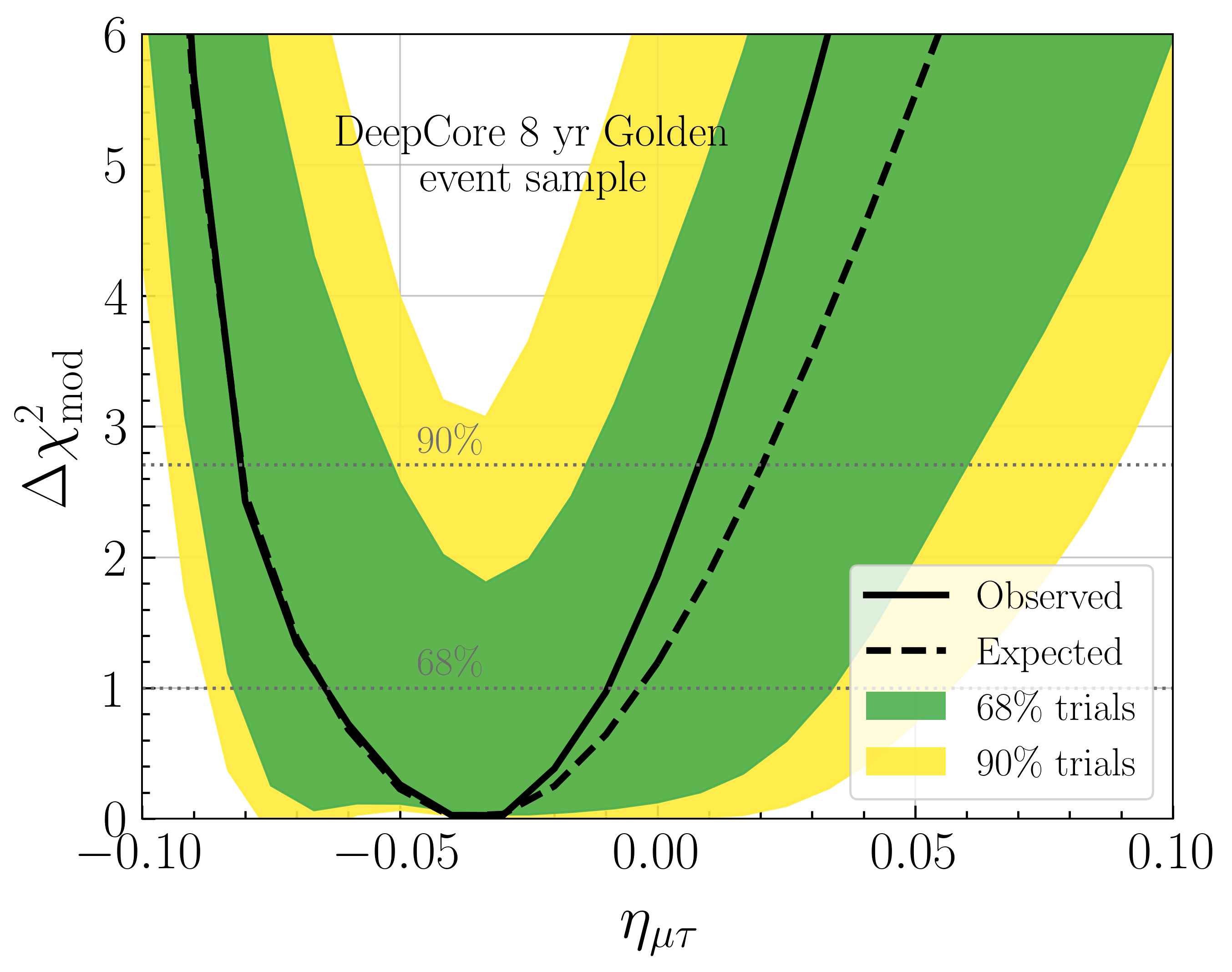}
    
 \caption{\textit{Left panel.} Observed (solid black) and expected (dashed black) constraints on the magnitude, $|\eta_{\mu\tau}|$, and phase, $\phi_{\mu\tau}$, at 90\% C.L. (2 DOF), obtained using the eight-year IceCube DeepCore golden event sample. The top (side) subpanel shows the 1D projection onto $|\eta_{\mu\tau}|$ ($\phi_{\mu\tau}$), with $\Delta\chi^2_\text{mod}$ profiled over the other parameter. The gray dotted lines indicate the confidence levels for 1 DOF. \textit{Right panel.} Observed (solid black) and expected (dashed black) $\Delta\chi^2_\text{mod}$ profiles as a function of the real-valued $\eta_{\mu\tau}$ parameter, with the phase $\phi_{\mu\tau}$ fixed to $0$ and $\pi$, corresponding to positive and negative values of $\eta_{\mu\tau}$, respectively. The shaded bands represent the 68\% and 90\% ranges of the expected $\Delta\chi^2_\text{mod}$ distributions obtained from 500 statistically fluctuated pseudo-experiments.}
    \label{fig:result_eta_mutau}
\end{figure} 

The left panel of Fig.~\ref{fig:result_eta_mutau} shows the allowed regions in the $|\eta_{\mu\tau}|$--$\phi_{\mu\tau}$ plane at the 90\% confidence level (C.L.) for two degrees of freedom (DOF). The observed contour (solid black) agrees well with the expected contour (dashed black), obtained by taking the best-fit values marked by the red star as the true values. The top (side) subpanel presents the one-dimensional projection of $\Delta\chi^2_{\rm mod}$ onto the magnitude (phase) of $\eta_{\mu\tau}$, obtained by profiling over the phase (magnitude). From the one-dimensional projection for the magnitude, we obtain an upper limit of $|\eta_{\mu\tau}|\leq 0.16$ at 90\% confidence level. The phase remains unconstrained at 90\% C.L. because the fit allows $|\eta_{\mu\tau}|$ to approach zero for any phase.

The right panel of Fig.~\ref{fig:result_eta_mutau} shows the $\Delta\chi^2_{\rm mod}$ profiles for the real-valued $\eta_{\mu\tau}$ parameter. The phase is fixed to $\phi_{\mu\tau}=0$ for positive $\eta_{\mu\tau}$ and $\phi_{\mu\tau}=\pi$ for negative $\eta_{\mu\tau}$. The solid and dashed black curves represent the observed and expected $\Delta\chi^2_{\rm mod}$ profiles, respectively. The resulting 90\% C.L. allowed interval is $[-\,0.081 \,, 0.008]$. The observed and expected profiles are consistent with the $\Delta\chi^2_{\rm mod}$ distributions obtained from statistically fluctuated pseudo-experiments.

\begin{figure}[htp!]
 \centering
 \includegraphics[width=0.49\linewidth]{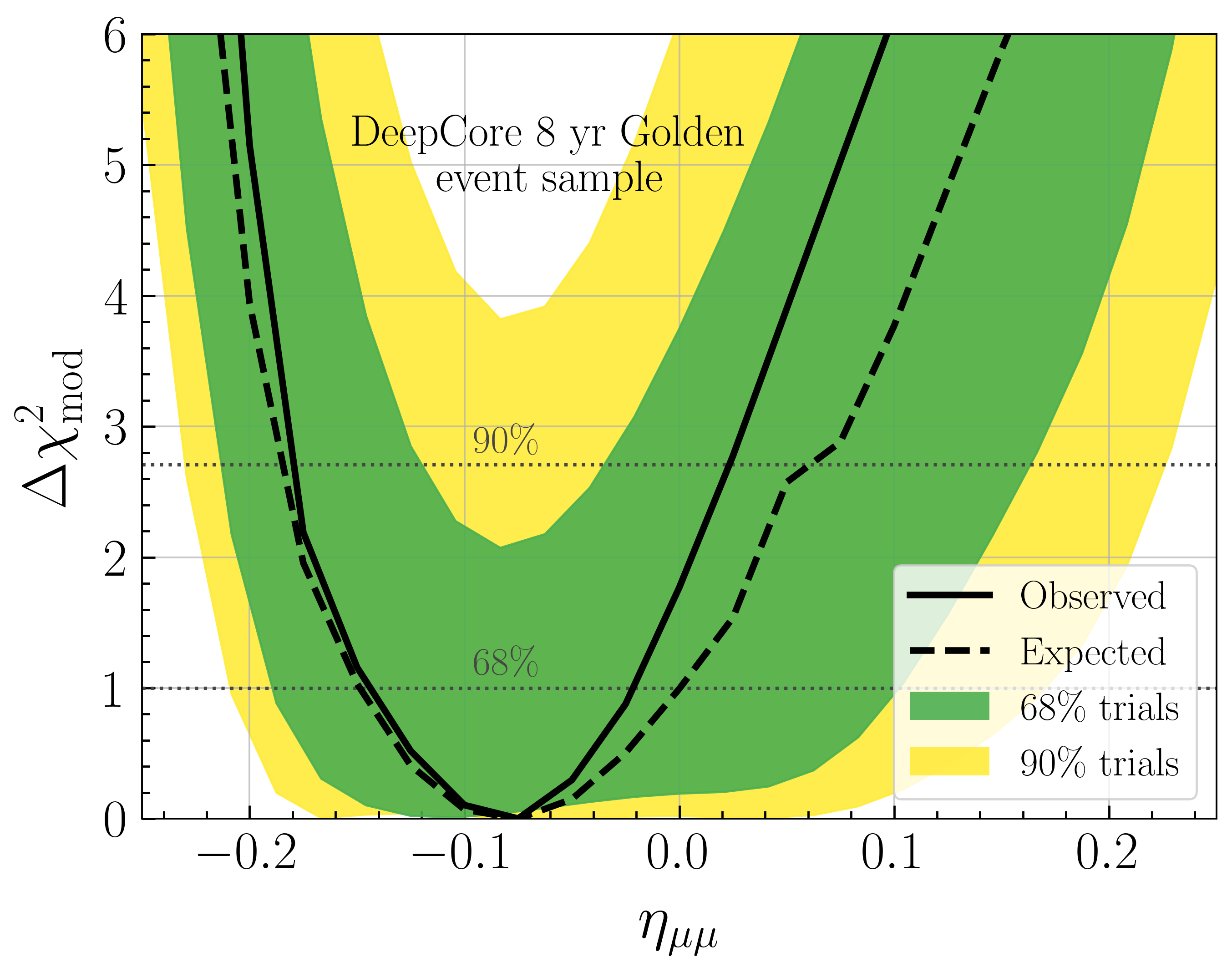}
 \includegraphics[width=0.49\linewidth]{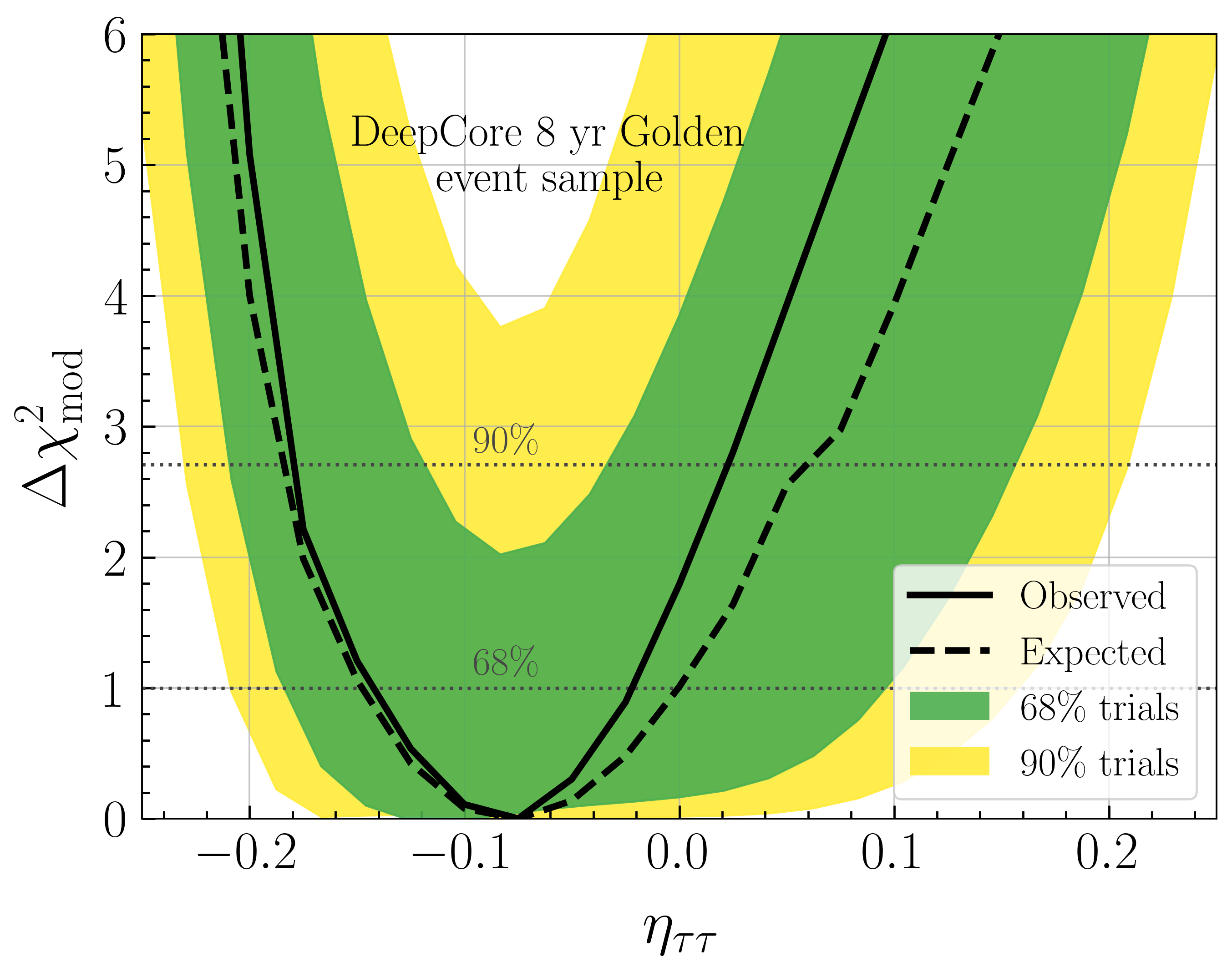}
 \caption{\textit{Left panel.} Observed (solid black) and expected (dashed black) $\Delta\chi^2_\text{mod}$ profiles as a function of the parameter $\eta_{\mu\mu}$. \textit{Right panel.} Observed (solid black) and expected (dashed black) $\Delta\chi^2_\text{mod}$ profiles as a function of the parameter $\eta_{\tau\tau}$. In both panels, the shaded bands represent the 68\% and 90\% ranges of the expected $\Delta\chi^2_\text{mod}$ distributions obtained from 500 statistically fluctuated pseudo-experiments.}
    \label{fig:result_eta_mumu_tautau}
\end{figure} 

The left panel of Fig.~\ref{fig:result_eta_mumu_tautau} presents the $\Delta\chi^2_{\rm mod}$ profile for the SNSI parameter $\eta_{\mu\mu}$. The solid and dashed black curves correspond to the observed and expected profiles, respectively. The 90\% C.L. allowed interval obtained from the observed $\Delta\chi^2_{\rm mod}$ profile (solid black curve) is $[-\,0.181\,, 0.023]$. The observed and expected profiles are consistent with the $\Delta\chi^2_{\rm mod}$ distributions obtained from pseudo-experiments and remain within the corresponding $1\sigma$ bands. The right panel of Fig.~\ref{fig:result_eta_mumu_tautau} shows a similar profile for $\eta_{\tau\tau}$, with an observed 90\% C.L. interval of $[-\,0.181\,, 0.023]$.

In Fig.~\ref{fig:result_eta_mumu_tautau}, we observe that the constraints on the SNSI parameters $\eta_{\mu\mu}$ and $\eta_{\tau\tau}$ are almost identical. This similarity arises because the simultaneous transformations $\eta_{\mu\mu} \leftrightarrow \eta_{\tau\tau}$ and $\theta_{23} \rightarrow \pi/2 - \theta_{23}$ leave $P(\nu_\mu \rightarrow \nu_\mu)$ nearly unchanged. Appendix~\ref{app:uu_tt_symmetry} shows that this symmetry is exact in the two-flavor limit. The best-fit values of $\eta_{\mu\mu}=-0.078$ and $\eta_{\tau\tau}=-0.077$ are nearly identical, whereas the best-fit values of $\theta_{23}$ for these two fits are $48.761^\circ$ and $41.820^\circ$, respectively. These angles lie in opposite octants and sum to $90.581^\circ$, close to the $90^\circ$ expected from the two-flavor symmetry. This supports the proposed interpretation, particularly given the dominance of $\nu_\mu$ disappearance in the golden event sample of IceCube DeepCore. In the full three-flavor framework, electron-flavor mixing, the solar mass-squared splitting, and contributions from other event channels can break this correspondence. The two $\chi^2$ profiles need not be identical in the full analysis.

\section{Interpretation of constraints in terms of scalar mediator parameters}

\begin{figure}[htp!]
	\includegraphics[width=\linewidth]{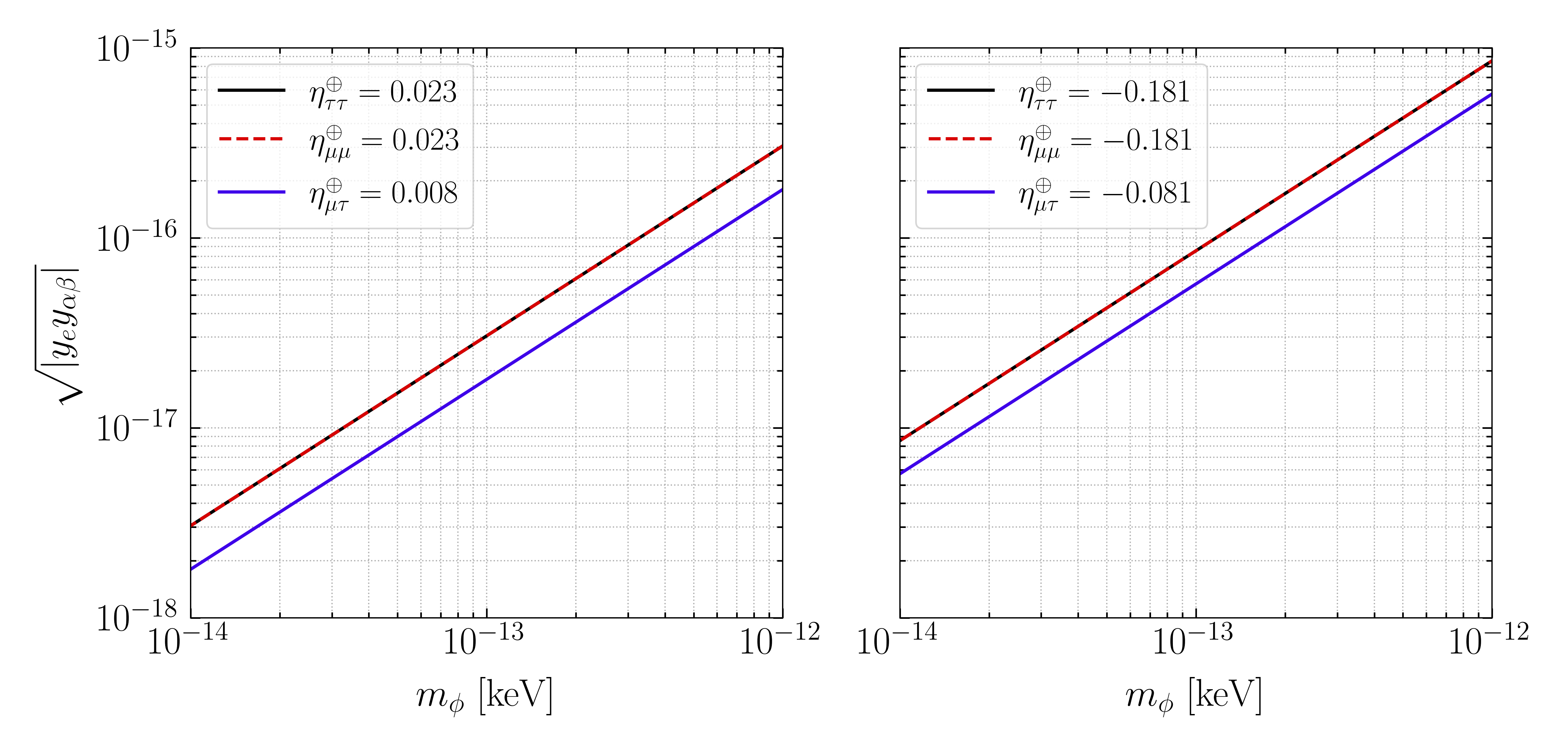}
	\caption{IceCube DeepCore constraints on $\sqrt{|y_e y_{\alpha\beta}|}$ as a function of the scalar mediator mass $m_\phi$ for positive (left) and negative (right) real coupling products $y_e y_{\alpha\beta}$. The solid black, dashed red, and solid blue curves correspond to 90\% C.L. constraints on $\eta_{\tau\tau}$, $\eta_{\mu\mu}$, and $\eta_{\mu\tau}$, respectively.}
	\label{fig:m-y-comparison}
\end{figure}

Figure~\ref{fig:m-y-comparison} presents our atmospheric neutrino constraints in terms of the scalar mediator mass $m_\phi$ and the effective Yukawa coupling $\sqrt{|y_e y_{\alpha\beta}|}$.
With the sign convention adopted in Eq.~\eqref{eq:snsi_lagragian}, a positive (negative) real coupling product $y_e y_{\alpha\beta}$ corresponds to a positive (negative) value of $\eta_{\alpha\beta}^{\oplus}$. In obtaining the mass--coupling bounds, we use the 12-layered PREM density model following the parametrization introduced in Sec.~\ref{sec:formalism}, instead of assuming a constant average Earth density.
The left and right panels of Fig.~\ref{fig:m-y-comparison} show the bounds for positive and negative real coupling products, respectively.
The solid black, dashed red, and solid blue curves correspond to $\eta_{\tau\tau}$, $\eta_{\mu\mu}$, and $\eta_{\mu\tau}$, respectively.

For sufficiently light scalar mediators, the interaction range becomes comparable to the characteristic length scales of the matter distribution, and the local-density approximation is no longer justified. In this regime, finite-source effects can modify both the magnitude and spatial dependence of the scalar-induced neutrino mass correction~\cite{Babu:2019iml}. Although the constraints on the Yukawa couplings are expected to saturate in the ultralight mediator limit for an isolated finite source, a quantitative determination of these constraints requires a dedicated oscillation and statistical analysis incorporating the nonlocal scalar field. We restrict the interpretation in Fig.~\ref{fig:m-y-comparison} to $m_\phi\geq 10^{-14}\,\mathrm{keV}$.
At the lower endpoint, $m_\phi=10^{-14}\,\mathrm{keV}=10^{-11}\,\mathrm{eV}$, the interaction range is $\lambda_\phi=\hbar c/m_\phi\simeq 19.7\,\mathrm{km}$.


\section{Summary and Outlook} 
\label{sec:summary}

We have constrained scalar nonstandard neutrino interactions (SNSI) using eight years of publicly available atmospheric neutrino data from IceCube DeepCore.
The golden sample of 21,914 events is dominated by muon neutrino charged-current interactions, making it particularly sensitive to scalar-induced modifications of the $\nu_\mu$ disappearance probability.
To our knowledge, these are the first constraints on SNSI from IceCube DeepCore, complementing the earlier analysis of fully contained SK-I events~\cite{Hu:2025SKSNSI}.

We find no significant evidence for SNSI in a three-flavor analysis that incorporates Earth's density and electron fraction profiles, the detector response, and the relevant systematic uncertainties. Assuming normal mass ordering, a negligible lightest neutrino mass, and a scalar-induced mass correction proportional to the local electron number density, we obtain the following individual constraints, varying one real SNSI parameter at a time with all others fixed to zero.
\begin{align}
	-0.081 &\leq \eta_{\mu\tau} \leq 0.008, \\
	-0.181 &\leq \eta_{\mu\mu} \leq 0.023, \\
	-0.181 &\leq \eta_{\tau\tau} \leq 0.023,
\end{align}
at 90\% C.L. for real SNSI parameters. Allowing the off-diagonal parameter $\eta_{\mu\tau}$ to be complex, we obtain $|\eta_{\mu\tau}|\leq 0.16$ at 90\% C.L. after profiling over its phase. The observed asymmetry between the constraints on positive and negative SNSI parameters highlights the importance of retaining the sign of the scalar-induced mass correction when interpreting experimental limits. The nearly identical constraints on $\eta_{\mu\mu}$ and $\eta_{\tau\tau}$ can be understood in terms of a symmetry of the muon neutrino survival probability under the simultaneous transformations $\eta_{\mu\mu}\leftrightarrow\eta_{\tau\tau}$ and $\theta_{23}\rightarrow\pi/2-\theta_{23}$, which is exact in the two-flavor limit.

Future analyses of the observed data incorporating both mass orderings with a full treatment of detector systematic uncertainties, while allowing the lightest neutrino mass and several SNSI parameters to vary simultaneously, would further establish the robustness of these constraints.
Larger event samples and improved reconstruction at IceCube DeepCore, the IceCube Upgrade, KM3NeT/ORCA, and Hyper-Kamiokande, together with complementary measurements at DUNE, offer further opportunities to probe scalar-mediated neutrino interactions.

\section{Acknowledgments} 

We thank Sudipta Das for useful discussions. S.K.A., J.K., and A.K. acknowledge support from the Department of Atomic Energy (DAE), Government of India, under Project Identification No. RIO 4004. They also acknowledge the Swarnajayanti Fellowship (Sanction Order No. DST/SJF/PSA-05/2019-20) from the Department of Science and Technology (DST), Government of India, and the research grant (Sanction Order No. SB/SJF/2020-21/21) from the Anusandhan National Research Foundation (ANRF), Government of India, under the Swarnajayanti Fellowship. A.K.U. acknowledges financial support from the DST, Government of India (DST/INSPIRE Fellowship/2019/IF190755). We performed the numerical simulations on the Dell PowerEdge R660 server at the Institute of Physics, Bhubaneswar, India.

\begin{appendix}
	
\section{Expected event differences for negative SNSI parameters}
\label{app:neg_event_diff}

\begin{figure}[htp!]
	\centering
	\includegraphics[width=0.9\linewidth]{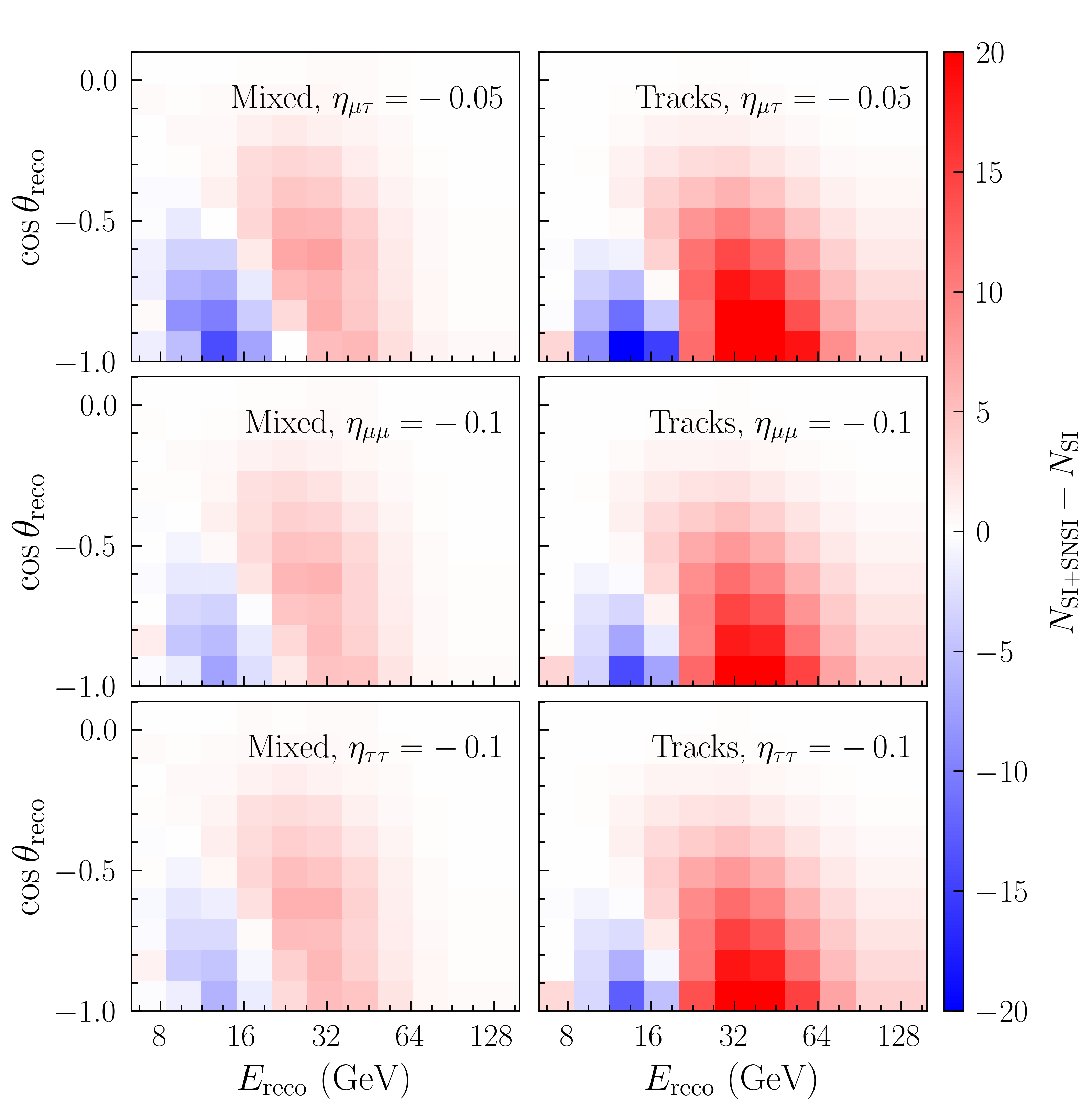}
	\caption{Differences in the expected event counts between the SI$+$SNSI and SI scenarios in the reconstructed ($E_\text{reco}$, $\cos\theta_\text{reco}$) plane. The top, middle, and bottom panels correspond to $\eta_{\mu\tau}= -\,0.05$, $\eta_{\mu\mu}=-\,0.1$, and $\eta_{\tau\tau}=-\,0.1$, respectively, with one SNSI parameter considered at a time and all other SNSI parameters set to zero. The left and right panels show the distributions for the mixed and track-like event samples, respectively. We use the nominal values of the nuisance parameters listed in Table~\ref{tab:systematic_params}.}
	\label{fig:event_dif_neg}
\end{figure}

Figure~\ref{fig:event_dif_neg} shows the differences in expected event counts between the SI$+$SNSI and SI scenarios for negative values of the SNSI parameters as functions of the reconstructed neutrino energy ($E_\text{reco}$) and the cosine of the reconstructed zenith angle ($\cos\theta_\text{reco}$). The left (right) panels correspond to the mixed (track-like) PID bin. The top, middle, and bottom panels show the event differences for the SNSI parameters $\eta_{\mu\tau} = -\,0.05$, $\eta_{\mu\mu} = -\,0.1$, and $\eta_{\tau\tau}=-\,0.1$, respectively. Only one SNSI parameter is nonzero at a time. For all three parameters, the patterns in the event counts reflect the features of the probability differences in Fig.~\ref{fig:prob_dif_mumu_mutau}. Changing the sign of an SNSI parameter broadly reverses the pattern of excesses and deficits in the reconstructed event counts. This demonstrates that the characteristic effects of SNSI on neutrino oscillations are retained at the reconstructed event level, even after accounting for contributions from all neutrino flavors, neutrino interaction kinematics, and the detector response.

\section{Effect of \texorpdfstring{$m_1$}{m1} on the SNSI sensitivity}
\label{app:m1_impact}	

\begin{figure}[htp!]
\centering
\includegraphics[width=\linewidth]{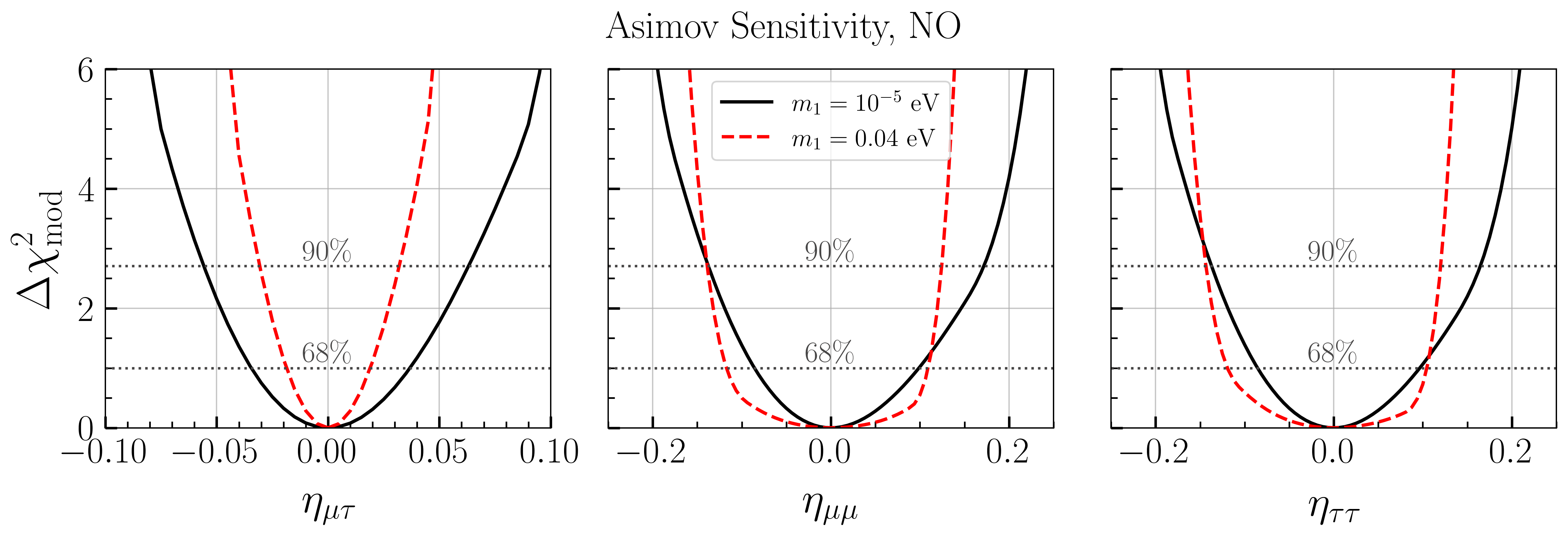}
\caption{Asimov sensitivities to the SNSI parameters $\eta_{\mu\tau}$ (left panel), $\eta_{\mu\mu}$ (middle panel), and $\eta_{\tau\tau}$ (right panel) for different values of $m_1$ used in both the Asimov data and the fit. The solid black and dashed red curves correspond to the fixed values of $m_1 = 10^{-5}~\text{eV}$ and $0.04~\text{eV}$, respectively.}
\label{fig:m1_impact}
\end{figure}

In the main analysis, we fix $m_1 = 10^{-5}~\text{eV}$, corresponding to a negligible lightest neutrino mass. Here we compare this choice with $m_1 = 0.04~\text{eV}$, a benchmark close to the 95\% upper bound for NO reported in Ref.~\cite{GAMBITCosmologyWorkgroup:2020rmf}. Figure~\ref{fig:m1_impact} shows the expected sensitivities to $\eta_{\mu\tau}$, $\eta_{\mu\mu}$, and $\eta_{\tau\tau}$ in the left, middle, and right panels, respectively, assuming NO. The solid black and dashed red curves correspond to $m_1 = 10^{-5}~\text{eV}$ and $0.04~\text{eV}$, respectively. In each fit, we fix $m_1$ to the value used to generate the Asimov data set. As shown in Table~\ref{tab:snsi_m1_bounds}, the 90\% C.L. interval narrows most in relative terms for $\eta_{\mu\tau}$. For the two diagonal parameters, the lower bounds remain unchanged at the precision shown.

\begin{table}[htbp]
\centering
\begin{tabular}{|l|c|c|}
\hline
\hline
\multirow{2}{*}{SNSI parameter} & \multicolumn{2}{c|}{90\% C.L. bounds} \\
\cline{2-3}
& $m_1 = 10^{-5}$ eV & $m_1 = 0.04$ eV \\
\hline
$\eta_{\mu\tau}$ & $[-\,0.05,\,0.06]$ & $[-\,0.03,\,0.03]$ \\
$\eta_{\mu\mu}$  & $[-\,0.14,\,0.17]$ & $[-\,0.14,\,0.12]$ \\
$\eta_{\tau\tau}$ & $[-\,0.14,\,0.16]$ & $[-\,0.14,\,0.12]$ \\
\hline
\hline
\end{tabular}
\caption{Expected 90\% C.L. intervals on the SNSI parameters for two different choices of the lightest neutrino mass, $m_1 = 10^{-5}$ eV (second column) and $m_1 = 0.04$ eV (third column).}
\label{tab:snsi_m1_bounds}
\end{table}
	
\section{Impact of the neutrino mass ordering on SNSI sensitivity}
\label{app:MO_impact}

To assess the impact of the mass ordering on the expected SNSI sensitivities, we allow both NO and IO in the fit. The public data release provides detector systematic uncertainties only for NO, so we omit these uncertainties in the comparisons in this appendix.

\begin{figure}[htp!]
	\centering
	\includegraphics[width=\linewidth]{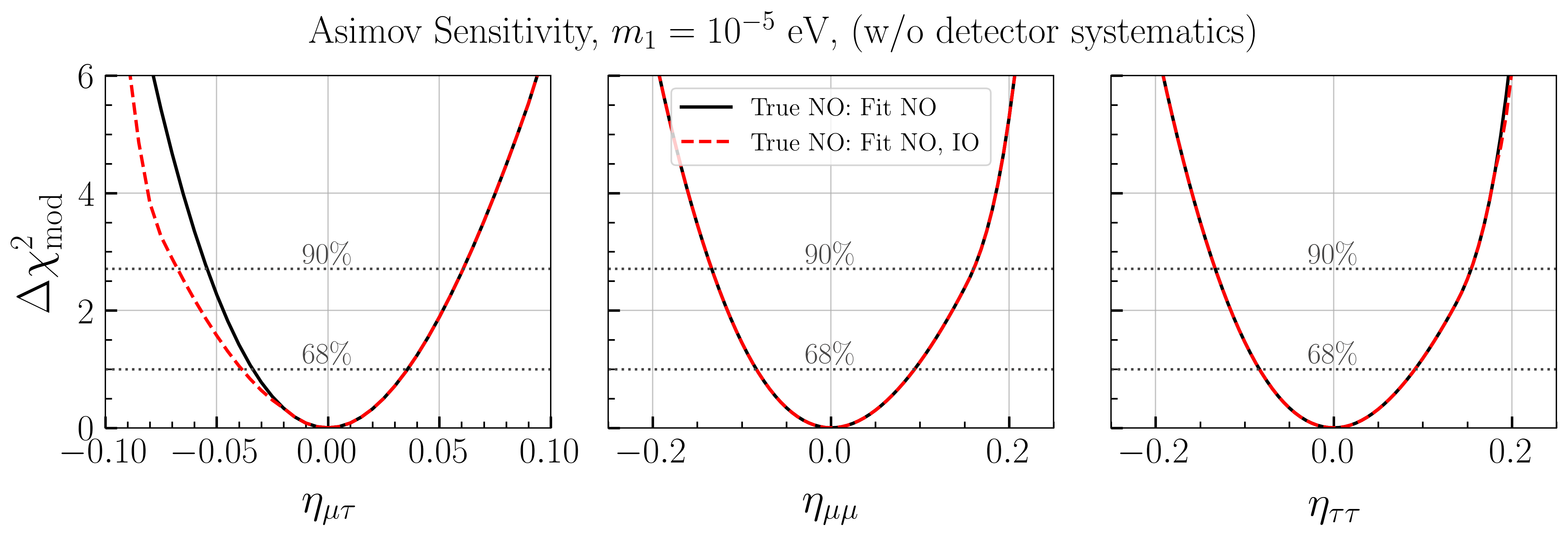}
	\caption{Expected sensitivities to $\eta_{\mu\tau}$ (left panel), $\eta_{\mu\mu}$ (middle panel), and $\eta_{\tau\tau}$ (right panel). The Asimov data assume NO. The fits either assume NO (solid black) or allow both NO and IO (dashed red). Detector systematic uncertainties are omitted.}
	\label{fig:mass_ordering_impact}
\end{figure}

\begin{figure}[htp!]
\centering
\includegraphics[width=\linewidth]{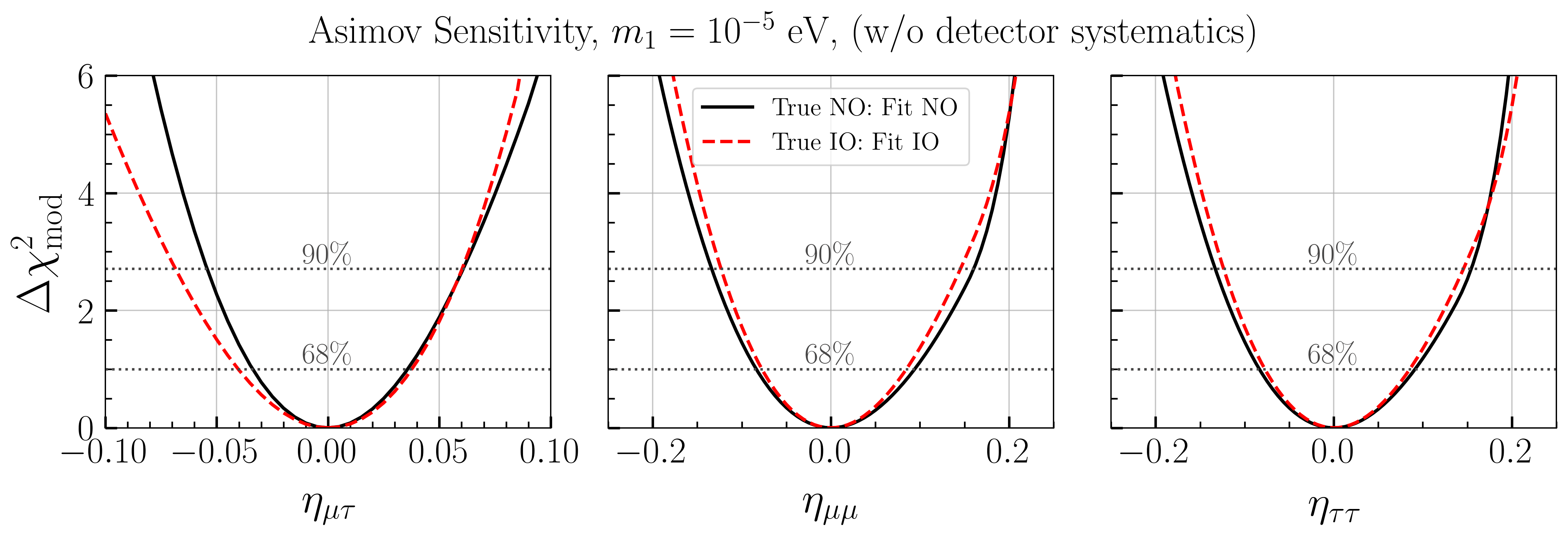}
\caption{Expected sensitivities to $\eta_{\mu\tau}$ (left panel), $\eta_{\mu\mu}$ (middle panel), and $\eta_{\tau\tau}$ (right panel). The Asimov data and the fit assume the same ordering, either NO (solid black) or IO (dashed red). Detector systematic uncertainties are omitted.}
\label{fig:mass_ordering_impact_no_io}
\end{figure}

Figure~\ref{fig:mass_ordering_impact} shows the expected sensitivities to $\eta_{\mu\tau}$, $\eta_{\mu\mu}$, and $\eta_{\tau\tau}$ in the left, middle, and right panels, respectively. We generate the Asimov data assuming NO. The solid black curves show the results for fits restricted to NO. For the dashed red curves, we retain the smaller of the two $\Delta\chi^2_\text{mod}$ values obtained by fitting NO and IO at each parameter point. Figure~\ref{fig:mass_ordering_impact_no_io} compares the sensitivities when the same ordering is assumed in the Asimov data and in the fit, either NO (solid black) or IO (dashed red).

With NO as the true ordering, allowing both orderings in the fit has little effect on the expected sensitivities, except for a modest weakening of the constraint on negative $\eta_{\mu\tau}$. A fit to the observed data assuming IO with a full treatment of detector systematic uncertainties would require additional information from the IceCube Collaboration.

\section{Data--MC agreement}
\label{app:data_mc}

\begin{figure}[htp!]
\centering
\includegraphics[width=0.7\linewidth]{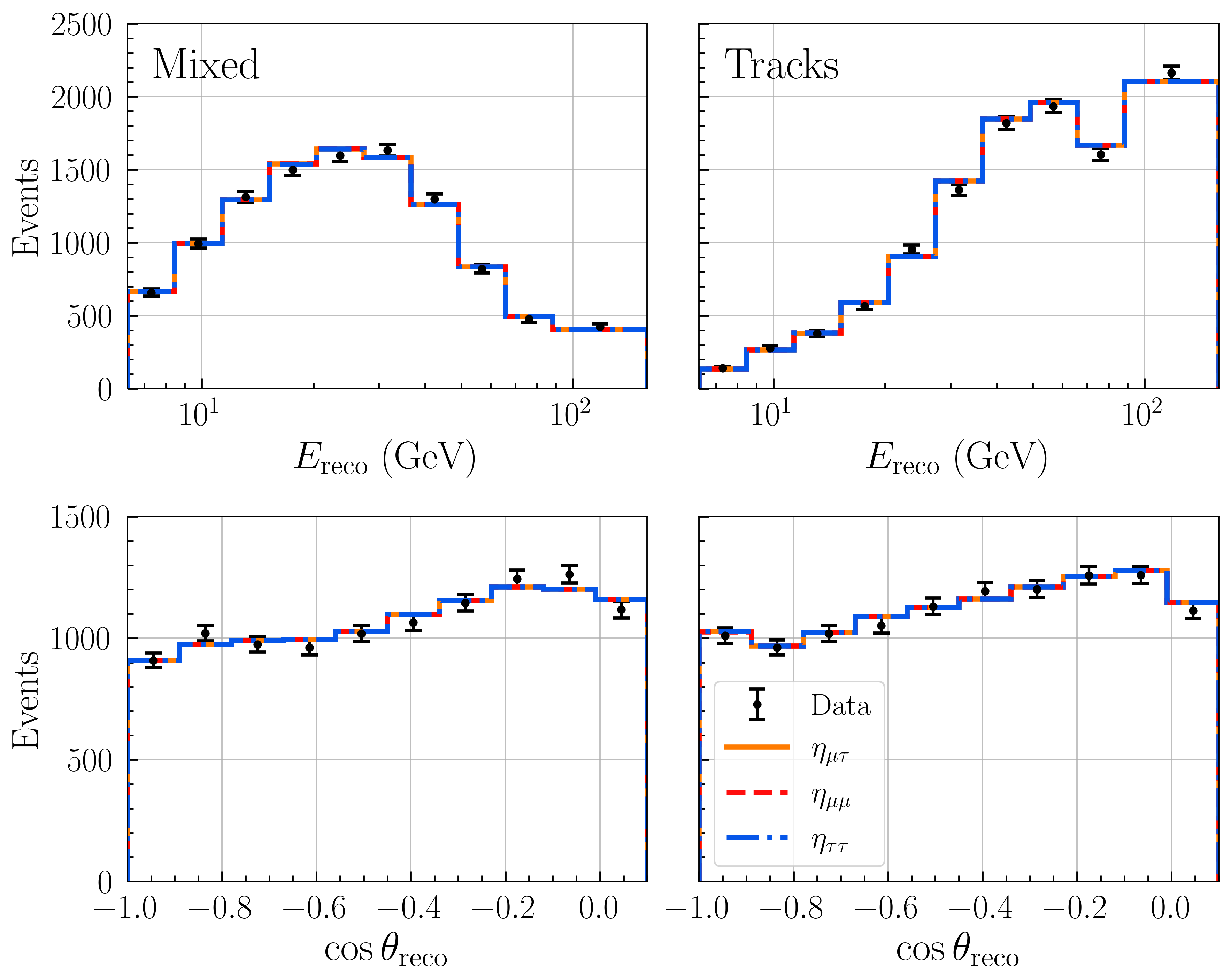}
\caption{Observed distributions of $E_{\rm reco}$ (top) and $\cos\theta_{\rm reco}$ (bottom) compared with the best-fit MC predictions for $\eta_{\mu\tau}$ (solid orange), $\eta_{\mu\mu}$ (dashed red), and $\eta_{\tau\tau}$ (dash-dotted blue), varied one at a time. Black points show the data, with error bars indicating statistical uncertainties. The left and right panels correspond to mixed and track-like events, respectively.}
\label{fig:data_mc_plot}
\end{figure}

Figure~\ref{fig:data_mc_plot} compares the observed distributions of $E_{\rm reco}$ and $\cos\theta_{\rm reco}$ with the best-fit MC predictions for the SI$+$SNSI scenarios considered in this work. We obtain each prediction by fitting one SNSI parameter at a time. The one-dimensional projections are shown separately for mixed and track-like events.

\section{Two-flavor symmetry between \texorpdfstring{$\eta_{\mu\mu}$ and $\eta_{\tau\tau}$ in $P(\nu_\mu \rightarrow \nu_\mu)$}{eta(mu,mu) and eta(tau,tau) in the muon neutrino survival probability}}
\label{app:uu_tt_symmetry}

To understand the similar constraints on the SNSI parameters $\eta_{\mu\mu}$ and $\eta_{\tau\tau}$, we discuss the two-flavor oscillation probability in the presence of SNSI. Neglecting $\theta_{13}$ and $\Delta m_{21}^2$ decouples the electron flavor. In the $(\nu_\mu,\nu_\tau)$ sector, the vacuum mass matrix is
\begin{align}
	M_0 &= U \begin{pmatrix}
		m_2 & 0 \\
		0 & m_3
	\end{pmatrix} U^\dagger \\
	    &= \begin{pmatrix}
		c_{23} & s_{23} \\
		-s_{23} & c_{23}
	\end{pmatrix} \begin{pmatrix}
		m_2 & 0 \\
		0 & m_3
	\end{pmatrix} \begin{pmatrix}
	c_{23} & -s_{23} \\
	s_{23} & c_{23}
	\end{pmatrix} \\
	&=\begin{pmatrix}m_2 c_{23}^2+m_3 s_{23}^2 &(m_3-m_2)s_{23}c_{23}\\
		(m_3-m_2)s_{23}c_{23}&m_2 s_{23}^2+m_3 c_{23}^2\end{pmatrix},
\end{align}
where $s_{23}=\sin\theta_{23}$, $c_{23}=\cos\theta_{23}$, and $m_2=m_1$ in the degenerate solar limit. With $k=\sqrt{|\Delta m_{31}^2|}$, the effective mass matrix for real diagonal SNSI is
\begin{equation}
	M_{\rm eff}(r)=M_0+k\begin{pmatrix}\eta_{\mu\mu}(r)&0\\0&\eta_{\tau\tau}(r)\end{pmatrix}
	=\begin{pmatrix}A&B\\B&D\end{pmatrix},
\end{equation}
with
\begin{align}
	A&=m_2c_{23}^2+m_3s_{23}^2+k\eta_{\mu\mu}(r),\\
	D&=m_2s_{23}^2+m_3c_{23}^2+k\eta_{\tau\tau}(r),\\
	B&=\tfrac12(m_3-m_2)\sin2\theta_{23}.
\end{align}
The Hamiltonian is given by
\begin{equation}
	H=\frac{M_{\rm eff}M_{\rm eff}^{\dagger}}{2E}
	=\frac{1}{2E}\begin{pmatrix}A^2+B^2&B(A+D)\\B(A+D)&D^2+B^2\end{pmatrix}.
\end{equation}
Diagonalizing $H$ gives the effective mixing amplitude and mass-squared splitting,
\begin{align}
	\sin^22\theta_{23}^{\rm eff}&=\frac{4B^2}{(D-A)^2+4B^2},\\
	\Delta m_{\rm eff}^2&=|A+D|\sqrt{(D-A)^2+4B^2}.
\end{align}
For a constant matter density, the two-flavor $\nu_\mu$ survival probability can be written in terms of the effective mixing angle and mass-squared splitting as
\begin{equation}
	P_{\mu\mu}=1-\sin^2 2\theta_{23}^{\rm eff}\sin^2\left(\frac{\Delta m_{\rm eff}^2 L}{4E}\right).
\end{equation}

To examine the effect of the simultaneous transformations
\begin{equation}
	\eta_{\mu\mu}\leftrightarrow\eta_{\tau\tau},\qquad
	\theta_{23}\rightarrow\frac{\pi}{2}-\theta_{23},
	\label{eq:transformation}
\end{equation}
on the survival probability, we consider the combinations
\begin{align}
	A+D&=m_2+m_3+k(\eta_{\mu\mu}+\eta_{\tau\tau}),\\
	D-A&=(m_3-m_2)\cos2\theta_{23}+k(\eta_{\tau\tau}-\eta_{\mu\mu}).
\end{align}
Under these transformations, $A$ and $D$ interchange while $B$ remains unchanged. Thus, $A+D$ is invariant and $D-A$ changes sign. Both the effective mixing amplitude and the mass-squared splitting are therefore invariant. For a single nonzero diagonal SNSI parameter, we obtain
\begin{equation}
	P_{\mu\mu}(\theta_{23},\eta,0)=P_{\mu\mu}(\pi/2-\theta_{23},0,\eta).
	\label{eq:prob_uu_tt}
\end{equation}
This correspondence also holds for an arbitrary matter density profile in the two-flavor limit. Under the simultaneous transformations in Eq.~\eqref{eq:transformation}, the propagation Hamiltonian transforms as $H^\prime(r) = \sigma_x H(r) \sigma_x$, where $\sigma_x$ is the first Pauli matrix. The evolution operator transforms in the same way. Since the two diagonal survival probabilities are identical for unitary two-flavor evolution, the invariance expressed in Eq.~\eqref{eq:prob_uu_tt} remains valid for a spatially varying matter density. In the full three-flavor framework, electron-flavor mixing and the solar mass-squared splitting can break this correspondence.
\end{appendix}

\bibliographystyle{JHEP}
\bibliography{References}

\providecommand{\href}[2]{#2}\begingroup\raggedright\begin{thebibliography}{10}

\bibitem{Super-Kamiokande:1998kpq}
{\scshape Super-Kamiokande} collaboration, \emph{{Evidence for oscillation of
  atmospheric neutrinos}},
  \href{https://doi.org/10.1103/PhysRevLett.81.1562}{\emph{Phys. Rev. Lett.}
  {\bfseries 81} (1998) 1562}
  [\href{https://arxiv.org/abs/hep-ex/9807003}{{\ttfamily hep-ex/9807003}}].

\bibitem{SNO:2002tuh}
{\scshape SNO} collaboration, \emph{{Direct evidence for neutrino flavor
  transformation from neutral current interactions in the Sudbury Neutrino
  Observatory}},
  \href{https://doi.org/10.1103/PhysRevLett.89.011301}{\emph{Phys. Rev. Lett.}
  {\bfseries 89} (2002) 011301}
  [\href{https://arxiv.org/abs/nucl-ex/0204008}{{\ttfamily nucl-ex/0204008}}].

\bibitem{Wolfenstein:1977ue}
L.~Wolfenstein, \emph{{Neutrino Oscillations in Matter}},
  \href{https://doi.org/10.1103/PhysRevD.17.2369}{\emph{Phys. Rev. D}
  {\bfseries 17} (1978) 2369}.

\bibitem{Mikheev:1986gs}
S.P.~Mikheev and A.Y.~Smirnov, \emph{{Resonance enhancement of oscillations in
  matter and solar neutrino spectroscopy}}, {\emph{Sov. J. Nucl. Phys.}
  {\bfseries 42} (1985) 913}.

\bibitem{Mikheev:1986wj}
S.P.~Mikheev and A.Y.~Smirnov, \emph{{Resonant amplification of neutrino
  oscillations in matter and solar neutrino spectroscopy}},
  \href{https://doi.org/10.1007/BF02508049}{\emph{Nuovo Cim. C} {\bfseries 9}
  (1986) 17}.

\bibitem{Pontecorvo:1957cp}
B.~Pontecorvo, \emph{{Mesonium and Antimesonium}}, {\emph{Sov. Phys. JETP}
  {\bfseries 6} (1958) 429}.

\bibitem{Maki:1962mu}
Z.~Maki, M.~Nakagawa and S.~Sakata, \emph{{Remarks on the unified model of
  elementary particles}}, \href{https://doi.org/10.1143/PTP.28.870}{\emph{Prog.
  Theor. Phys.} {\bfseries 28} (1962) 870}.

\bibitem{Pontecorvo:1967fh}
B.~Pontecorvo, \emph{{Neutrino Experiments and the Problem of Conservation of
  Leptonic Charge}}, {\emph{Zh. Eksp. Teor. Fiz.} {\bfseries 53} (1967) 1717}.

\bibitem{VALLE:1987}
J.~Valle, \emph{Resonant oscillations of massless neutrinos in matter},
  \href{https://doi.org/https://doi.org/10.1016/0370-2693(87)90947-6}{\emph{Physics
  Letters B} {\bfseries 199} (1987) 432}.

\bibitem{GUZZO:1991}
M.~Guzzo, A.~Masiero and S.~Petcov, \emph{On the msw effect with massless
  neutrinos and no mixing in the vacuum},
  \href{https://doi.org/https://doi.org/10.1016/0370-2693(91)90984-X}{\emph{Physics
  Letters B} {\bfseries 260} (1991) 154}.

\bibitem{HUBER:2001}
P.~Huber and J.~Valle, \emph{Non-standard interactions: atmospheric versus
  neutrino factory experiments},
  \href{https://doi.org/https://doi.org/10.1016/S0370-2693(01)01319-3}{\emph{Physics
  Letters B} {\bfseries 523} (2001) 151}.

\bibitem{Fornengo:2001}
N.~Fornengo, M.~Maltoni, R.~Tom\`as~Bayo and J.W.F.~Valle, \emph{Probing
  neutrino nonstandard interactions with atmospheric neutrino data},
  \href{https://doi.org/10.1103/PhysRevD.65.013010}{\emph{Phys. Rev. D}
  {\bfseries 65} (2001) 013010}.

\bibitem{Guzzo:2002}
A.M.~Gago, M.M.~Guzzo, P.C.~de~Holanda, H.~Nunokawa, O.L.G.~Peres, V.~Pleitez
  et~al., \emph{Global analysis of the post-sno solar neutrino data for
  standard and nonstandard oscillation mechanisms},
  \href{https://doi.org/10.1103/PhysRevD.65.073012}{\emph{Phys. Rev. D}
  {\bfseries 65} (2002) 073012}.

\bibitem{Gonzalez-Garcia:2004}
M.C.~Gonzalez-Garcia and M.~Maltoni, \emph{{Atmospheric neutrino oscillations
  and new physics}},
  \href{https://doi.org/10.1103/PhysRevD.70.033010}{\emph{Phys. Rev. D}
  {\bfseries 70} (2004) 033010}
  [\href{https://arxiv.org/abs/hep-ph/0404085}{{\ttfamily hep-ph/0404085}}].

\bibitem{Kopp:2008}
J.~Kopp, M.~Lindner, T.~Ota and J.~Sato, \emph{{Non-standard neutrino
  interactions in reactor and superbeam experiments}},
  \href{https://doi.org/10.1103/PhysRevD.77.013007}{\emph{Phys. Rev. D}
  {\bfseries 77} (2008) 013007}
  [\href{https://arxiv.org/abs/0708.0152}{{\ttfamily 0708.0152}}].

\bibitem{Kopp:2010}
J.~Kopp, P.A.N.~Machado and S.J.~Parke, \emph{Interpretation of minos data in
  terms of nonstandard neutrino interactions},
  \href{https://doi.org/10.1103/PhysRevD.82.113002}{\emph{Phys. Rev. D}
  {\bfseries 82} (2010) 113002}.

\bibitem{Mitsuka:2011}
{\scshape Super-Kamiokande} collaboration, \emph{Study of nonstandard neutrino
  interactions with atmospheric neutrino data in super-kamiokande i and ii},
  \href{https://doi.org/10.1103/PhysRevD.84.113008}{\emph{Phys. Rev. D}
  {\bfseries 84} (2011) 113008}.

\bibitem{Gonzalez-Garcia:2011}
M.C.~Gonzalez-Garcia, M.~Maltoni and J.~Salvado, \emph{{Testing matter effects
  in propagation of atmospheric and long-baseline neutrinos}},
  \href{https://doi.org/10.1007/JHEP05(2011)075}{\emph{JHEP} {\bfseries 05}
  (2011) 075} [\href{https://arxiv.org/abs/1103.4365}{{\ttfamily 1103.4365}}].

\bibitem{Ohlsson:2013}
T.~Ohlsson, \emph{Status of non-standard neutrino interactions},
  \href{https://doi.org/10.1088/0034-4885/76/4/044201}{\emph{Reports on
  Progress in Physics} {\bfseries 76} (2013) 044201}.

\bibitem{Gonzalez-Garcia:2013}
M.C.~Gonzalez-Garcia and M.~Maltoni, \emph{{Determination of matter potential
  from global analysis of neutrino oscillation data}},
  \href{https://doi.org/10.1007/JHEP09(2013)152}{\emph{JHEP} {\bfseries 09}
  (2013) 152} [\href{https://arxiv.org/abs/1307.3092}{{\ttfamily 1307.3092}}].

\bibitem{Esmaili:2013}
A.~Esmaili and A.Y.~Smirnov, \emph{{Probing Non-Standard Interaction of
  Neutrinos with IceCube and DeepCore}},
  \href{https://doi.org/10.1007/JHEP06(2013)026}{\emph{JHEP} {\bfseries 06}
  (2013) 026} [\href{https://arxiv.org/abs/1304.1042}{{\ttfamily 1304.1042}}].

\bibitem{Choubey:2015}
S.~Choubey, A.~Ghosh, T.~Ohlsson and D.~Tiwari, \emph{{Neutrino Physics with
  Non-Standard Interactions at INO}},
  \href{https://doi.org/10.1007/JHEP12(2015)126}{\emph{JHEP} {\bfseries 12}
  (2015) 126} [\href{https://arxiv.org/abs/1507.02211}{{\ttfamily
  1507.02211}}].

\bibitem{Miranda:2015}
O.G.~Miranda and H.~Nunokawa, \emph{{Non standard neutrino interactions:
  current status and future prospects}},
  \href{https://doi.org/10.1088/1367-2630/17/9/095002}{\emph{New J. Phys.}
  {\bfseries 17} (2015) 095002}
  [\href{https://arxiv.org/abs/1505.06254}{{\ttfamily 1505.06254}}].

\bibitem{Mocioiu:2015}
I.~Mocioiu and W.~Wright, \emph{{Non-standard neutrino interactions in the
  mu\textendash{}tau sector}},
  \href{https://doi.org/10.1016/j.nuclphysb.2015.02.016}{\emph{Nucl. Phys. B}
  {\bfseries 893} (2015) 376}
  [\href{https://arxiv.org/abs/1410.6193}{{\ttfamily 1410.6193}}].

\bibitem{Salvado:2016}
J.~Salvado, O.~Mena, S.~Palomares-Ruiz and N.~Rius, \emph{{Non-standard
  interactions with high-energy atmospheric neutrinos at IceCube}},
  \href{https://doi.org/10.1007/JHEP01(2017)141}{\emph{JHEP} {\bfseries 01}
  (2017) 141} [\href{https://arxiv.org/abs/1609.03450}{{\ttfamily
  1609.03450}}].

\bibitem{Farzan:2018}
Y.~Farzan and M.~Tortola, \emph{{Neutrino oscillations and Non-Standard
  Interactions}}, \href{https://doi.org/10.3389/fphy.2018.00010}{\emph{Front.
  in Phys.} {\bfseries 6} (2018) 10}
  [\href{https://arxiv.org/abs/1710.09360}{{\ttfamily 1710.09360}}].

\bibitem{IceCube:2018}
{\scshape IceCube} collaboration, \emph{{Search for Nonstandard Neutrino
  Interactions with IceCube DeepCore}},
  \href{https://doi.org/10.1103/PhysRevD.97.072009}{\emph{Phys. Rev. D}
  {\bfseries 97} (2018) 072009}
  [\href{https://arxiv.org/abs/1709.07079}{{\ttfamily 1709.07079}}].

\bibitem{Esteban:2018}
I.~Esteban, M.C.~Gonzalez-Garcia, M.~Maltoni, I.~Martinez-Soler and J.~Salvado,
  \emph{{Updated constraints on non-standard interactions from global analysis
  of oscillation data}},
  \href{https://doi.org/10.1007/JHEP08(2018)180}{\emph{JHEP} {\bfseries 08}
  (2018) 180} [\href{https://arxiv.org/abs/1805.04530}{{\ttfamily
  1805.04530}}].

\bibitem{Proceedings:2019}
P.S.~Bhupal~Dev et~al., \emph{{Neutrino Non-Standard Interactions: A Status
  Report}}, \href{https://doi.org/10.21468/SciPostPhysProc.2.001}{\emph{SciPost
  Phys. Proc.} {\bfseries 2} (2019) 001}
  [\href{https://arxiv.org/abs/1907.00991}{{\ttfamily 1907.00991}}].

\bibitem{Khatun:2020}
A.~Khatun, S.S.~Chatterjee, T.~Thakore and S.~Kumar~Agarwalla, \emph{{Enhancing
  sensitivity to non-standard neutrino interactions at INO combining muon and
  hadron information}},
  \href{https://doi.org/10.1140/epjc/s10052-020-8097-1}{\emph{Eur. Phys. J. C}
  {\bfseries 80} (2020) 533}
  [\href{https://arxiv.org/abs/1907.02027}{{\ttfamily 1907.02027}}].

\bibitem{Kumar:2021}
A.~Kumar, A.~Khatun, S.K.~Agarwalla and A.~Dighe, \emph{{A New Approach to
  Probe Non-Standard Interactions in Atmospheric Neutrino Experiments}},
  \href{https://doi.org/10.1007/JHEP04(2021)159}{\emph{JHEP} {\bfseries 04}
  (2021) 159} [\href{https://arxiv.org/abs/2101.02607}{{\ttfamily
  2101.02607}}].

\bibitem{HernandezRey:2021}
{\scshape ANTARES, KM3NeT} collaboration, \emph{{Search for neutrino
  non-standard interactions with ANTARES and KM3NeT-ORCA}},
  \href{https://doi.org/10.1088/1748-0221/16/09/C09016}{\emph{JINST} {\bfseries
  16} (2021) C09016} [\href{https://arxiv.org/abs/2107.14296}{{\ttfamily
  2107.14296}}].

\bibitem{Agarwalla:2021}
S.K.~Agarwalla, S.~Das, M.~Masud and P.~Swain, \emph{{Evolution of neutrino
  mass-mixing parameters in matter with non-standard interactions}},
  \href{https://doi.org/10.1007/JHEP11(2021)094}{\emph{JHEP} {\bfseries 11}
  (2021) 094} [\href{https://arxiv.org/abs/2103.13431}{{\ttfamily
  2103.13431}}].

\bibitem{IceCube:2021}
{\scshape IceCube} collaboration, \emph{{All-flavor constraints on nonstandard
  neutrino interactions and generalized matter potential with three years of
  IceCube DeepCore data}},
  \href{https://doi.org/10.1103/PhysRevD.104.072006}{\emph{Phys. Rev. D}
  {\bfseries 104} (2021) 072006}
  [\href{https://arxiv.org/abs/2106.07755}{{\ttfamily 2106.07755}}].

\bibitem{IceCube:2022ubv}
{\scshape IceCube} collaboration, \emph{{Strong Constraints on Neutrino
  Nonstandard Interactions from TeV-Scale $\nu_u$ Disappearance at IceCube}},
  \href{https://doi.org/10.1103/PhysRevLett.129.011804}{\emph{Phys. Rev. Lett.}
  {\bfseries 129} (2022) 011804}
  [\href{https://arxiv.org/abs/2201.03566}{{\ttfamily 2201.03566}}].

\bibitem{ANTARES:2022}
{\scshape ANTARES} collaboration, \emph{{Search for non-standard neutrino
  interactions with 10 years of ANTARES data}},
  \href{https://doi.org/10.1007/JHEP07(2022)048}{\emph{JHEP} {\bfseries 07}
  (2022) 048} [\href{https://arxiv.org/abs/2112.14517}{{\ttfamily
  2112.14517}}].

\bibitem{Coloma:2023ixt}
P.~Coloma, M.C.~Gonzalez-Garcia, M.~Maltoni, J.P.~Pinheiro and S.~Urrea,
  \emph{{Global constraints on non-standard neutrino interactions with quarks
  and electrons}}, \href{https://doi.org/10.1007/JHEP08(2023)032}{\emph{JHEP}
  {\bfseries 08} (2023) 032}
  [\href{https://arxiv.org/abs/2305.07698}{{\ttfamily 2305.07698}}].

\bibitem{NOvA:2024lti}
{\scshape NOvA} collaboration, \emph{{Search for CP-Violating Neutrino
  Nonstandard Interactions with the NOvA Experiment}},
  \href{https://doi.org/10.1103/PhysRevLett.133.201802}{\emph{Phys. Rev. Lett.}
  {\bfseries 133} (2024) 201802}
  [\href{https://arxiv.org/abs/2403.07266}{{\ttfamily 2403.07266}}].

\bibitem{KM3NeT:2024pte}
{\scshape KM3NeT} collaboration, \emph{{Search for non-standard neutrino
  interactions with the first six detection units of KM3NeT/ORCA}},
  \href{https://doi.org/10.1088/1475-7516/2025/02/073}{\emph{JCAP} {\bfseries
  02} (2025) 073} [\href{https://arxiv.org/abs/2411.19078}{{\ttfamily
  2411.19078}}].

\bibitem{Krishnamoorthi:2025wie}
J.~Krishnamoorthi, A.K.~Upadhyay, A.~Kumar and S.K.~Agarwalla, \emph{{Probing
  Earth's core using atmospheric neutrino oscillations in the presence of NSI
  at INO-ICAL}}, \href{https://doi.org/10.1007/JHEP10(2025)213}{\emph{JHEP}
  {\bfseries 10} (2025) 213}
  [\href{https://arxiv.org/abs/2507.02167}{{\ttfamily 2507.02167}}].

\bibitem{Krishnamoorthi:2025efw}
J.~Krishnamoorthi, A.~Kumar and S.K.~Agarwalla, \emph{{Stringent constraints on
  nonstandard neutrino interactions using high-purity
  {\ensuremath{\nu}}{\ensuremath{\mu}} CC events in IceCube DeepCore}},
  \href{https://doi.org/10.1103/2n9h-csnl}{\emph{Phys. Rev. D} {\bfseries 114}
  (2026) 075009} [\href{https://arxiv.org/abs/2512.22632}{{\ttfamily
  2512.22632}}].

\bibitem{Krishnamoorthi:2026zve}
J.~Krishnamoorthi, A.~Kumar and S.K.~Agarwalla, \emph{{$\delta_{CP}$-free
  constraints on NSI parameters $\epsilon_{e\mu}$ and $\epsilon_{e\tau}$ using
  high-purity $\nu_\mu$ CC events at IceCube DeepCore}},
  \href{https://doi.org/10.1103/jv6k-crql}{\emph{Phys. Rev. D} {\bfseries 114}
  (2026) 015007} [\href{https://arxiv.org/abs/2604.16157}{{\ttfamily
  2604.16157}}].

\bibitem{Ge:2018uhz}
S.-F.~Ge and S.J.~Parke, \emph{{Scalar Nonstandard Interactions in Neutrino
  Oscillation}},
  \href{https://doi.org/10.1103/PhysRevLett.122.211801}{\emph{Phys. Rev. Lett.}
  {\bfseries 122} (2019) 211801}
  [\href{https://arxiv.org/abs/1812.08376}{{\ttfamily 1812.08376}}].

\bibitem{Babu:2019iml}
K.S.~Babu, G.~Chauhan and P.S.~Bhupal~Dev, \emph{{Neutrino nonstandard
  interactions via light scalars in the Earth, Sun, supernovae, and the early
  Universe}}, \href{https://doi.org/10.1103/PhysRevD.101.095029}{\emph{Phys.
  Rev. D} {\bfseries 101} (2020) 095029}
  [\href{https://arxiv.org/abs/1912.13488}{{\ttfamily 1912.13488}}].

\bibitem{Medhi:2021wxj}
A.~Medhi, D.~Dutta and M.M.~Devi, \emph{{Exploring the effects of scalar non
  standard interactions on the CP violation sensitivity at DUNE}},
  \href{https://doi.org/10.1007/JHEP06(2022)129}{\emph{JHEP} {\bfseries 06}
  (2022) 129} [\href{https://arxiv.org/abs/2111.12943}{{\ttfamily
  2111.12943}}].

\bibitem{Medhi:2022qmu}
A.~Medhi, M.M.~Devi and D.~Dutta, \emph{{Imprints of scalar NSI on the
  CP-violation sensitivity using synergy among DUNE, T2HK and T2HKK}},
  \href{https://doi.org/10.1007/JHEP01(2023)079}{\emph{JHEP} {\bfseries 01}
  (2023) 079} [\href{https://arxiv.org/abs/2209.05287}{{\ttfamily
  2209.05287}}].

\bibitem{Denton:2022pxt}
P.B.~Denton, A.~Giarnetti and D.~Meloni, \emph{{How to identify different new
  neutrino oscillation physics scenarios at DUNE}},
  \href{https://doi.org/10.1007/JHEP02(2023)210}{\emph{JHEP} {\bfseries 02}
  (2023) 210} [\href{https://arxiv.org/abs/2210.00109}{{\ttfamily
  2210.00109}}].

\bibitem{Gupta:2023wct}
A.~Gupta, D.~Majumdar and S.~Prakash, \emph{{Neutrino oscillation measurements
  with KamLAND and JUNO in the presence of scalar NSI}},
  \href{https://doi.org/10.1016/j.dark.2025.102011}{\emph{Phys. Dark Univ.}
  {\bfseries 49} (2025) 102011}
  [\href{https://arxiv.org/abs/2306.07343}{{\ttfamily 2306.07343}}].

\bibitem{Medhi:2024rsi}
A.~Medhi, A.~Sarker and M.M.~Devi, \emph{{Scalar NSI: a unique tool for
  constraining absolute neutrino masses via neutrino oscillations}},
  \href{https://doi.org/10.1140/epjc/s10052-025-14089-x}{\emph{Eur. Phys. J. C}
  {\bfseries 85} (2025) 380}
  [\href{https://arxiv.org/abs/2307.05348}{{\ttfamily 2307.05348}}].

\bibitem{Singha:2023set}
D.K.~Singha, R.~Majhi, L.~Panda, M.~Ghosh and R.~Mohanta, \emph{{Study of
  scalar nonstandard interaction at the Protvino to super-ORCA experiment}},
  \href{https://doi.org/10.1103/PhysRevD.109.095038}{\emph{Phys. Rev. D}
  {\bfseries 109} (2024) 095038}
  [\href{https://arxiv.org/abs/2308.10789}{{\ttfamily 2308.10789}}].

\bibitem{Sarker:2023qzp}
A.~Sarker, A.~Medhi, D.~Bezboruah, M.M.~Devi and D.~Dutta, \emph{{Impact of
  scalar NSI on the neutrino mass ordering sensitivity at DUNE, HK and KNO}},
  \href{https://doi.org/10.1007/JHEP06(2024)128}{\emph{JHEP} {\bfseries 06}
  (2024) 128} [\href{https://arxiv.org/abs/2309.12249}{{\ttfamily
  2309.12249}}].

\bibitem{ESSnuSB:2023lbg}
{\scshape ESSnuSB} collaboration, \emph{{Study of nonstandard interactions
  mediated by a scalar field at the ESSnuSB experiment}},
  \href{https://doi.org/10.1103/PhysRevD.109.115010}{\emph{Phys. Rev. D}
  {\bfseries 109} (2024) 115010}
  [\href{https://arxiv.org/abs/2310.10749}{{\ttfamily 2310.10749}}].

\bibitem{Dutta:2024hqq}
B.~Dutta, S.~Ghosh, K.J.~Kelly, T.~Li, A.~Thompson and A.~Verma,
  \emph{{Non-standard neutrino interactions mediated by a light scalar at
  DUNE}}, \href{https://doi.org/10.1007/JHEP07(2024)213}{\emph{JHEP} {\bfseries
  07} (2024) 213} [\href{https://arxiv.org/abs/2401.02107}{{\ttfamily
  2401.02107}}].

\bibitem{Sarker:2024ytu}
A.~Sarker, D.~Bezboruah, A.~Medhi and M.M.~Devi, \emph{{Sensitivity of DUNE in
  the presence of off-diagonal scalar NSI parameters}},
  \href{https://doi.org/10.1103/dj83-rw9c}{\emph{Phys. Rev. D} {\bfseries 112}
  (2025) 035042} [\href{https://arxiv.org/abs/2406.15307}{{\ttfamily
  2406.15307}}].

\bibitem{Denton:2024upc}
P.B.~Denton, A.~Giarnetti and D.~Meloni, \emph{{Solar neutrinos and the
  strongest oscillation constraints on scalar NSI}},
  \href{https://doi.org/10.1007/JHEP01(2025)097}{\emph{JHEP} {\bfseries 01}
  (2025) 097} [\href{https://arxiv.org/abs/2409.15411}{{\ttfamily
  2409.15411}}].

\bibitem{Bezboruah:2024yhk}
D.~Bezboruah, D.S.~Chattopadhyay, A.~Medhi, A.~Sarker and M.M.~Devi,
  \emph{{Neutrino oscillations in presence of diagonal elements of scalar NSI:
  an analytic approach}},
  \href{https://doi.org/10.1007/JHEP12(2024)222}{\emph{JHEP} {\bfseries 12}
  (2025) 222} [\href{https://arxiv.org/abs/2410.05250}{{\ttfamily
  2410.05250}}].

\bibitem{Pusty:2024hcn}
S.K.~Pusty, R.~Majhi, D.K.~Singha, M.~Ghosh and R.~Mohanta, \emph{{Impact of
  scalar NSI with off-diagonal parameters at DUNE and P2SO}},
  \href{https://doi.org/10.1140/epjc/s10052-025-15014-y}{\emph{Eur. Phys. J. C}
  {\bfseries 85} (2025) 1294}
  [\href{https://arxiv.org/abs/2410.23014}{{\ttfamily 2410.23014}}].

\bibitem{Dutta:2025rxh}
B.~Dutta, A.~Karthikeyan, N.~Mishra, Y.~Porto and L.E.~Strigari, \emph{{Scalar
  non-standard neutrino interactions in Galactic supernovae}},
  \href{https://arxiv.org/abs/2508.16558}{{\ttfamily 2508.16558}}.

\bibitem{Das:2025zts}
S.~Das and M.H.~Reno, \emph{{Probing scalar non-standard interaction of
  supernova neutrinos in next-generation neutrino experiments}},
  \href{https://doi.org/10.1088/1475-7516/2026/02/076}{\emph{JCAP} {\bfseries
  02} (2026) 076} [\href{https://arxiv.org/abs/2508.16510}{{\ttfamily
  2508.16510}}].

\bibitem{Flores:2026vbx}
L.J.~Flores, R.~Pacheco-Ak{\'e}, E.~Peinado, G.~Sanchez~Garcia and
  E.~V{\'a}zquez-J{\'a}uregui, \emph{{Constraints on light sterile neutrinos
  and scalar nonstandard interactions using the first reactor antineutrino
  oscillation results at JUNO}},
  \href{https://doi.org/10.1103/5zws-wpcc}{\emph{Phys. Rev. D} {\bfseries 113}
  (2026) 115030} [\href{https://arxiv.org/abs/2603.24677}{{\ttfamily
  2603.24677}}].

\bibitem{Choubey:2026jiq}
S.~Choubey and A.~Lund, \emph{{Neutrino mass ordering in JUNO at risk from
  scalar NSI induced resonance}},
  \href{https://arxiv.org/abs/2602.05564}{{\ttfamily 2602.05564}}.

\bibitem{Hu:2025SKSNSI}
Z.~Hu, \emph{{Study of Scalar Non-Standard Neutrino Interactions and
  Development of a Pre-supernova Alert System at Super-Kamiokande}},
  {{\href{https://www-sk.icrr.u-tokyo.ac.jp/sk/_pdf/articles/2025/Zhuojun_PhDThesis.pdf}{Ph.D.
  thesis}}}, Kyoto University, September, 2025.

\bibitem{DVN/B4RITM_2025}
{IceCube Collaboration}, \emph{{Replication Data for: Measurement of
  atmospheric neutrino mixing with improved IceCube DeepCore calibration and
  data processing}},  2025.
\newblock 10.7910/DVN/B4RITM.

\bibitem{Chattopadhyay:2026cbo}
S.~Chattopadhyay, A.~Kumar and S.K.~Agarwalla, \emph{{New constraints on
  nonunitary neutrino mixing from 8~years of IceCube DeepCore atmospheric
  neutrino data}}, \href{https://doi.org/10.1103/266n-9qrs}{\emph{Phys. Rev. D}
  {\bfseries 114} (2026) 115019}
  [\href{https://arxiv.org/abs/2607.02355}{{\ttfamily 2607.02355}}].

\bibitem{Garg:2026rmy}
G.~Garg, J.~Krishnamoorthi, A.~Kumar and S.K.~Agarwalla, \emph{{Constraints on
  long-range neutrino interactions from a variety of $U(1)^\prime$ symmetries
  using atmospheric neutrinos at IceCube DeepCore}},
  \href{https://arxiv.org/abs/2606.03443}{{\ttfamily 2606.03443}}.

\bibitem{Garg:2026gwx}
G.~Garg, J.~Krishnamoorthi, A.~Kumar and S.K.~Agarwalla, \emph{{First
  constraints on long-range neutrino interactions using IceCube DeepCore}},
  \href{https://doi.org/10.1103/zx4x-89k6}{\emph{Phys. Rev. D} {\bfseries 114}
  (2026) 095042} [\href{https://arxiv.org/abs/2601.01220}{{\ttfamily
  2601.01220}}].

\bibitem{Dziewonski:1981xy}
A.M.~Dziewonski and D.L.~Anderson, \emph{{Preliminary reference earth model}},
  \href{https://doi.org/10.1016/0031-9201(81)90046-7}{\emph{Phys. Earth Planet.
  Interiors} {\bfseries 25} (1981) 297}.

\bibitem{Rott:2015kwa}
C.~Rott, A.~Taketa and D.~Bose, \emph{{Spectrometry of the Earth using Neutrino
  Oscillations}}, \href{https://doi.org/10.1038/srep15225}{\emph{Sci. Rep.}
  {\bfseries 5} (2015) 15225}
  [\href{https://arxiv.org/abs/1502.04930}{{\ttfamily 1502.04930}}].

\bibitem{GAMBITCosmologyWorkgroup:2020rmf}
{\scshape GAMBIT Cosmology Workgroup} collaboration, \emph{{Strengthening the
  bound on the mass of the lightest neutrino with terrestrial and cosmological
  experiments}}, \href{https://doi.org/10.1103/PhysRevD.103.123508}{\emph{Phys.
  Rev. D} {\bfseries 103} (2021) 123508}
  [\href{https://arxiv.org/abs/2009.03287}{{\ttfamily 2009.03287}}].

\bibitem{Capozzi:2026uaf}
F.~Capozzi, E.~Lisi, F.~Marcone and A.~Marrone, \emph{{Global analysis of
  neutrino oscillations and mass ordering in the light of JUNO}},
  \href{https://arxiv.org/abs/2612.34662}{{\ttfamily 2612.34662}}.

\bibitem{Esteban:2026few}
I.~Esteban, M.C.~Gonzalez-Garcia, M.~Maltoni, I.~Martinez-Soler, J.P.~Pinheiro
  and T.~Schwetz, \emph{{NuFit 7.0: global analysis of three-flavor neutrino
  oscillations: robustness or fragility of the mass ordering determination}},
  \href{https://arxiv.org/abs/2612.27390}{{\ttfamily 2612.27390}}.

\bibitem{Beccaria:2026uzw}
M.~Beccaria, D.V.~Forero, P.~Mart{\'\i}nez-Mirav{\'e}, C.A.~Ternes,
  M.~T{\'o}rtola and J.W.F.~Valle, \emph{{Global fit analysis of neutrino
  oscillations in the JUNO era}},
  \href{https://arxiv.org/abs/2612.18488}{{\ttfamily 2612.18488}}.

\bibitem{Choubey:2026ihy}
S.~Choubey and A.~Lund, \emph{{The Scalar MSW Effect: Compact analytical
  formulas for neutrino oscillations with large matter effects, including
  $\mu-\mu$ and $\tau-\tau$ dominant matter potentials}},
  \href{https://arxiv.org/abs/2610.02107}{{\ttfamily 2610.02107}}.

\bibitem{IceCube:2016zyt}
{\scshape IceCube} collaboration, \emph{{The IceCube Neutrino Observatory:
  Instrumentation and Online Systems}},
  \href{https://doi.org/10.1088/1748-0221/12/03/P03012}{\emph{JINST} {\bfseries
  12} (2017) P03012} [\href{https://arxiv.org/abs/1612.05093}{{\ttfamily
  1612.05093}}].

\bibitem{Abbasi_2010}
{\scshape IceCube} collaboration, \emph{Calibration and characterization of the
  icecube photomultiplier tube},
  \href{https://doi.org/10.1016/j.nima.2010.03.102}{\emph{Nuclear Instruments
  and Methods in Physics Research Section A: Accelerators, Spectrometers,
  Detectors and Associated Equipment} {\bfseries 618} (2010) 139}.

\bibitem{IceCube:2011ucd}
{\scshape IceCube} collaboration, \emph{{The Design and Performance of IceCube
  DeepCore}},
  \href{https://doi.org/10.1016/j.astropartphys.2012.01.004}{\emph{Astropart.
  Phys.} {\bfseries 35} (2012) 615}
  [\href{https://arxiv.org/abs/1109.6096}{{\ttfamily 1109.6096}}].

\bibitem{IceCube:2014flw}
{\scshape IceCube} collaboration, \emph{{Determining neutrino oscillation
  parameters from atmospheric muon neutrino disappearance with three years of
  IceCube DeepCore data}},
  \href{https://doi.org/10.1103/PhysRevD.91.072004}{\emph{Phys. Rev. D}
  {\bfseries 91} (2015) 072004}
  [\href{https://arxiv.org/abs/1410.7227}{{\ttfamily 1410.7227}}].

\bibitem{IceCube:2017lak}
{\scshape IceCube} collaboration, \emph{{Measurement of Atmospheric Neutrino
  Oscillations at 6{\textendash}56 GeV with IceCube DeepCore}},
  \href{https://doi.org/10.1103/PhysRevLett.120.071801}{\emph{Phys. Rev. Lett.}
  {\bfseries 120} (2018) 071801}
  [\href{https://arxiv.org/abs/1707.07081}{{\ttfamily 1707.07081}}].

\bibitem{IceCube:2019dqi}
{\scshape IceCube} collaboration, \emph{{Measurement of Atmospheric Tau
  Neutrino Appearance with IceCube DeepCore}},
  \href{https://doi.org/10.1103/PhysRevD.99.032007}{\emph{Phys. Rev. D}
  {\bfseries 99} (2019) 032007}
  [\href{https://arxiv.org/abs/1901.05366}{{\ttfamily 1901.05366}}].

\bibitem{IceCube:2020phf}
{\scshape IceCube} collaboration, \emph{{eV-Scale Sterile Neutrino Search Using
  Eight Years of Atmospheric Muon Neutrino Data from the IceCube Neutrino
  Observatory}},
  \href{https://doi.org/10.1103/PhysRevLett.125.141801}{\emph{Phys. Rev. Lett.}
  {\bfseries 125} (2020) 141801}
  [\href{https://arxiv.org/abs/2005.12942}{{\ttfamily 2005.12942}}].

\bibitem{IceCube:2020tka}
{\scshape IceCube} collaboration, \emph{{Searching for eV-scale sterile
  neutrinos with eight years of atmospheric neutrinos at the IceCube Neutrino
  Telescope}}, \href{https://doi.org/10.1103/PhysRevD.102.052009}{\emph{Phys.
  Rev. D} {\bfseries 102} (2020) 052009}
  [\href{https://arxiv.org/abs/2005.12943}{{\ttfamily 2005.12943}}].

\bibitem{IceCubeCollaboration:2023wtb}
{\scshape IceCube} collaboration, \emph{{Measurement of atmospheric neutrino
  mixing with improved IceCube DeepCore calibration and data processing}},
  \href{https://doi.org/10.1103/PhysRevD.108.012014}{\emph{Phys. Rev. D}
  {\bfseries 108} (2023) 012014}
  [\href{https://arxiv.org/abs/2304.12236}{{\ttfamily 2304.12236}}].

\bibitem{IceCubeCollaboration:2024ssx}
{\scshape IceCube} collaboration, \emph{{Measurement of Atmospheric Neutrino
  Oscillation Parameters Using Convolutional Neural Networks with 9.3 Years of
  Data in IceCube DeepCore}},
  \href{https://doi.org/10.1103/PhysRevLett.134.091801}{\emph{Phys. Rev. Lett.}
  {\bfseries 134} (2025) 091801}
  [\href{https://arxiv.org/abs/2405.02163}{{\ttfamily 2405.02163}}].

\bibitem{IceCubeCollaboration:2024nle}
{\scshape IceCube} collaboration, \emph{{Search for an eV-Scale Sterile
  Neutrino Using Improved High-Energy {\ensuremath{\nu}}{\ensuremath{\mu}}
  Event Reconstruction in IceCube}},
  \href{https://doi.org/10.1103/PhysRevLett.133.201804}{\emph{Phys. Rev. Lett.}
  {\bfseries 133} (2024) 201804}
  [\href{https://arxiv.org/abs/2405.08070}{{\ttfamily 2405.08070}}].

\bibitem{IceCube:2024pky}
{\scshape IceCube} collaboration, \emph{{Exploration of mass splitting and
  muon/tau mixing parameters for an eV-scale sterile neutrino with IceCube}},
  \href{https://doi.org/10.1016/j.physletb.2024.139077}{\emph{Phys. Lett. B}
  {\bfseries 858} (2024) 139077}
  [\href{https://arxiv.org/abs/2406.00905}{{\ttfamily 2406.00905}}].

\bibitem{IceCube:2024dlz}
{\scshape IceCube} collaboration, \emph{{Search for a light sterile neutrino
  with 7.5~years of IceCube DeepCore data}},
  \href{https://doi.org/10.1103/PhysRevD.110.072007}{\emph{Phys. Rev. D}
  {\bfseries 110} (2024) 072007}
  [\href{https://arxiv.org/abs/2407.01314}{{\ttfamily 2407.01314}}].

\bibitem{IceCube:2025kve}
{\scshape IceCube} collaboration, \emph{{Search for Heavy Neutral Leptons with
  IceCube DeepCore}},  \href{https://arxiv.org/abs/2502.09454}{{\ttfamily
  2502.09454}}.

\bibitem{Chattopadhyay:2025ulr}
S.~Chattopadhyay, J.~Krishnamoorthi and A.K.~Upadhyay, \emph{{Demonstrating the
  ability of IceCube DeepCore to probe Earth{\textquoteright}s interior with
  atmospheric neutrino oscillations}},
  \href{https://doi.org/10.1140/epjs/s11734-025-01741-6}{\emph{Eur. Phys. J.
  ST} {\bfseries 234} (2025) 5055}
  [\href{https://arxiv.org/abs/2502.18995}{{\ttfamily 2502.18995}}].

\bibitem{IceCube:2018ikn}
{\scshape IceCube} collaboration, \emph{{Computational techniques for the
  analysis of small signals in high-statistics neutrino oscillation
  experiments}}, \href{https://doi.org/10.1016/j.nima.2020.164332}{\emph{Nucl.
  Instrum. Meth. A} {\bfseries 977} (2020) 164332}
  [\href{https://arxiv.org/abs/1803.05390}{{\ttfamily 1803.05390}}].

\bibitem{IceCube:2023ahv}
{\scshape IceCube} collaboration, \emph{{A model independent parametrization of
  the optical properties of the refrozen IceCube drill holes}},
  \href{https://doi.org/10.22323/1.444.1034}{\emph{PoS} {\bfseries ICRC2023}
  (2023) 1034} [\href{https://arxiv.org/abs/2307.15298}{{\ttfamily
  2307.15298}}].

\bibitem{Honda:2015fha}
M.~Honda, M.~Sajjad~Athar, T.~Kajita, K.~Kasahara and S.~Midorikawa,
  \emph{{Atmospheric neutrino flux calculation using the NRLMSISE-00
  atmospheric model}},
  \href{https://doi.org/10.1103/PhysRevD.92.023004}{\emph{Phys. Rev. D}
  {\bfseries 92} (2015) 023004}
  [\href{https://arxiv.org/abs/1502.03916}{{\ttfamily 1502.03916}}].

\bibitem{Barr:2006it}
G.D.~Barr, T.K.~Gaisser, S.~Robbins and T.~Stanev, \emph{{Uncertainties in
  Atmospheric Neutrino Fluxes}},
  \href{https://doi.org/10.1103/PhysRevD.74.094009}{\emph{Phys. Rev. D}
  {\bfseries 74} (2006) 094009}
  [\href{https://arxiv.org/abs/astro-ph/0611266}{{\ttfamily
  astro-ph/0611266}}].

\bibitem{GENIE-cross}
{\scshape GENIE} collaboration, \emph{{Neutrino-nucleon cross-section model
  tuning in GENIE v3}},
  \href{https://doi.org/10.1103/PhysRevD.104.072009}{\emph{Phys. Rev. D}
  {\bfseries 104} (2021) 072009}
  [\href{https://arxiv.org/abs/2104.09179}{{\ttfamily 2104.09179}}].

\bibitem{Cooper-Sarkar:2011jtt}
A.~Cooper-Sarkar, P.~Mertsch and S.~Sarkar, \emph{{The high energy neutrino
  cross-section in the Standard Model and its uncertainty}},
  \href{https://doi.org/10.1007/JHEP08(2011)042}{\emph{JHEP} {\bfseries 08}
  (2011) 042} [\href{https://arxiv.org/abs/1106.3723}{{\ttfamily 1106.3723}}].

\bibitem{Esteban:2020cvm}
I.~Esteban, M.C.~Gonzalez-Garcia, M.~Maltoni, T.~Schwetz and A.~Zhou,
  \emph{{The fate of hints: updated global analysis of three-flavor neutrino
  oscillations}}, \href{https://doi.org/10.1007/JHEP09(2020)178}{\emph{JHEP}
  {\bfseries 09} (2020) 178}
  [\href{https://arxiv.org/abs/2007.14792}{{\ttfamily 2007.14792}}].

\bibitem{Cowan:2010js}
G.~Cowan, K.~Cranmer, E.~Gross and O.~Vitells, \emph{{Asymptotic formulae for
  likelihood-based tests of new physics}},
  \href{https://doi.org/10.1140/epjc/s10052-011-1554-0}{\emph{Eur. Phys. J. C}
  {\bfseries 71} (2011) 1554}
  [\href{https://arxiv.org/abs/1007.1727}{{\ttfamily 1007.1727}}].

\end{thebibliography}\endgroup
\end{document}